\documentclass[11pt,letterpaper]{article}
\usepackage[margin=1in]{geometry}
\usepackage[utf8]{inputenc}
\usepackage[T1]{fontenc}
\usepackage{lmodern}
\usepackage{amsmath,amssymb,amsfonts}
\usepackage{graphicx}
\usepackage{booktabs}
\usepackage{array}
\usepackage{ragged2e}
\usepackage{microtype}
\usepackage[round]{natbib}
\usepackage{url}
\usepackage[labelfont=bf]{caption}
\usepackage[colorlinks=true,linkcolor=blue,citecolor=blue,urlcolor=blue]{hyperref}

\title{\textbf{The beta window, betatone filters,\\ and FIR auditory filterbanks}}
\author{
  \textbf{Richard F. Lyon} \\
  Google Research, Mountain View, CA \\
  \texttt{dicklyon@acm.org}
}
\date{December 2026}

\begin{document}
\maketitle

\begin{abstract}
We introduce the beta window, a beta-distribution density on a finite interval, and the betatone filter, a finite-impulse-response (FIR) filter whose impulse response is a tone modulated by a beta window.  Symmetric beta windows are powers of the parabolic or Welch window; having no truncation step, their spectra decay faster than the truncated Gaussian's $-6$~dB/octave, and their betatones approximate Gabor filters with constant group delay.  Asymmetric beta windows give gammatone-like betatones with fast onsets; they relax toward symmetry for narrow-bandwidth filters, and approach gammatones for wide ones.

Betatone filters can be designed for any 3~dB bandwidth above the rectangular-window limit of 0.886 cycles per window length, exactly or with closed forms accurate to about 0.2\% (symmetric) and 0.4\% (asymmetric, along the gammatone peak rule).
In an auditory filterbank on Moore's ERB scale, the lowest channels request noise bandwidths narrower than a 25~ms FIR filter allows.  There, a truncated Gabor filter with LEAF's closed-form $\sigma$ silently comes out up to 29\% wider than requested; no 25~ms filter can meet those requests, and a betatone makes the limit explicit with a configurable floor, delivering the requested bandwidth wherever it is feasible.  With 32~ms filters, a 40-channel auditory betatone bank can match every channel's noise bandwidth to the Glasberg--Moore ERB at its center frequency.

Judged against 3~dB bandwidth rather than harris's worst-case processing loss, beta windows have far-out leakage comparable to Kaiser--Bessel and sine-power windows and lower than truncated Gaussians, at the cost of higher near-in sidelobes.  For a 155~Hz channel with 53~Hz bandwidth and 25~ms support, the symmetric betatone's response from 1 to 8~kHz is 28 to 53~dB below that of a truncated Gabor filter with the same 3~dB bandwidth.
\end{abstract}

\section{Introduction}
\label{sec:intro}

Modulating a real or complex sinusoidal tone with an amplitude envelope is the standard way to construct bandpass filters for audio analysis, speech processing, and computational models of hearing~\citep{patterson1992complex,lyon2017human}.  Two continuous-time envelope families have dominated auditory modeling:
\begin{enumerate}
    \item \textbf{Gabor (Gaussian) filters}: Built on the symmetric Gaussian, Gabor filters achieve the lower bound on the time--frequency uncertainty product~\citep{gabor1946theory} and have symmetric envelopes, so their group delay is constant.  Their skirts, however, fall much too steeply to model auditory filters realistically: from notched-noise masking, \citet{patterson1976auditory} found that a Gaussian fits the passband of the human auditory filter but not its skirts, which fall much more slowly.
    \item \textbf{Gammatone and gammachirp filters}: Built on the causal gamma density $\tau^{\gamma-1} e^{-2\pi b \tau}$ (time $\tau$, order $\gamma$, bandwidth parameter $b$), gammatones match the asymmetric temporal response, fast onset, and masking-derived filter shapes of cochlear filtering~\citep{patterson1992complex,irino1997gammachirp}.
\end{enumerate}

Both prototypes have infinite temporal tails: Gaussians extend in both directions, and gammatones decay exponentially as $\tau \to \infty$.  In analog circuits, gammatone filters are realized with resonant stages governed by linear ordinary differential equations; in classical digital signal processing, they are recursive infinite-impulse-response (IIR) filters, governed by linear difference equations.

Learnable audio frontends and other neural audio models, such as LEAF (learnable audio frontend)~\citep{zeghidour2021leaf}, SincNet~\citep{ravanelli2018speaker}, and Conv-TasNet~\citep{luo2019conv}, instead use finite-impulse-response (FIR) filterbanks implemented as 1D convolutions, which run efficiently in parallel on GPUs and TPUs and avoid backpropagating through recursive filter states.

Using continuous-time Gabor and gammatone prototypes as FIR filters forces a choice about their infinite support:
\begin{itemize}
    \item \textbf{Truncation steps in Gabor FIRs}: When a Gaussian envelope is truncated to a finite frame (for example, the 401-tap, 25~ms kernels at 16~kHz used in LEAF~\citep{zeghidour2021leaf}), its nonzero boundary values make step discontinuities.  As fred \citet{harris1978use} showed, a step discontinuity in time makes the frequency response decay asymptotically at only $-6$~dB/octave ($1/f$).  This floor replaces the super-exponential decay of the ideal Gaussian, so strong energy far from a channel's center frequency, such as upper formants and fricatives above a low-frequency channel, can leak into it.  The narrow, low-frequency channels are the ones truncated noticeably: at LEAF's initialization, the Gaussian of its 155~Hz channel is cut at 0.040 ($-28$~dB) and that of its 448~Hz channel at 0.0032 ($-50$~dB), while above about 1~kHz the cut is below $10^{-7}$ ($-140$~dB).  This floor governs a window's far-out leakage, the energy it passes far from its main lobe, as distinct from its near-in sidelobes, the few next to the main lobe that classical window comparisons emphasize.
    \item \textbf{Tail truncation in gammatone FIRs}: For a gammatone of order $\gamma = 4$, the decay rate $b$ is proportional to the filter's bandwidth.  In low-frequency channels with narrow bandwidths (40 to 60~Hz, say), the exponential tail extends well beyond a 25~ms frame, and truncating it leaves a step at the end of the frame, with the same $-6$~dB/octave floor.  For example, with $b = 1.019\,\text{ERB}(f)$, which makes the filter's noise bandwidth equal the auditory equivalent rectangular bandwidth (ERB)~\citep{patterson1992complex}, a fourth-order gammatone at 50~Hz peaks at 16~ms but takes 61~ms to fall by 40~dB; in a 25~ms frame it is cut off only about 3~dB below its peak.  Learnable gammatone frontends such as SpectNet~\citep{ansari2022spectnet} generate gammatone kernels of a fixed length without discussing this truncation.
\end{itemize}

To soften truncation, designers sometimes multiply by a secondary window, such as the Hann or Hamming taper used in SincNet~\citep{ravanelli2018speaker}.  A secondary window adds parameters, widens the passband (so the prototype must be retuned to hit a target bandwidth), and imposes its own minimum bandwidth.  We measure bandwidths in \emph{bins}, or cycles per window length: one bin is the reciprocal of the window length, which for a sampled window is the frequency spacing of the window's DFT without zero padding.  A Hann window alone has a 3~dB bandwidth of 1.44 bins, so no Hann-tapered Gabor or gammatone filter can be narrower than that.  We use two bandwidth measures, defined in Section~\ref{sec:metrics}: the 3~dB bandwidth and the noise bandwidth, the width of the rectangular filter that passes the same white-noise power, which for a window is its equivalent noise bandwidth (ENBW) and for an auditory filter is its ERB.

\subsection{The beta alternative}
In this paper, we take a simpler approach based on the beta distribution: the \emph{beta window} and the \emph{betatone filter family}.  Rather than truncating an infinite-support prototype, we start with envelope shapes from a probability density whose support is already finite: the \emph{beta distribution}, Pearson's type~I distribution \citep{pearson1895contributions}, on the normalized interval $t \in [0, 1]$.  Beta densities can approximate Gaussian and gamma densities.

\begin{figure}[t]
\centering
\includegraphics[width=\linewidth]{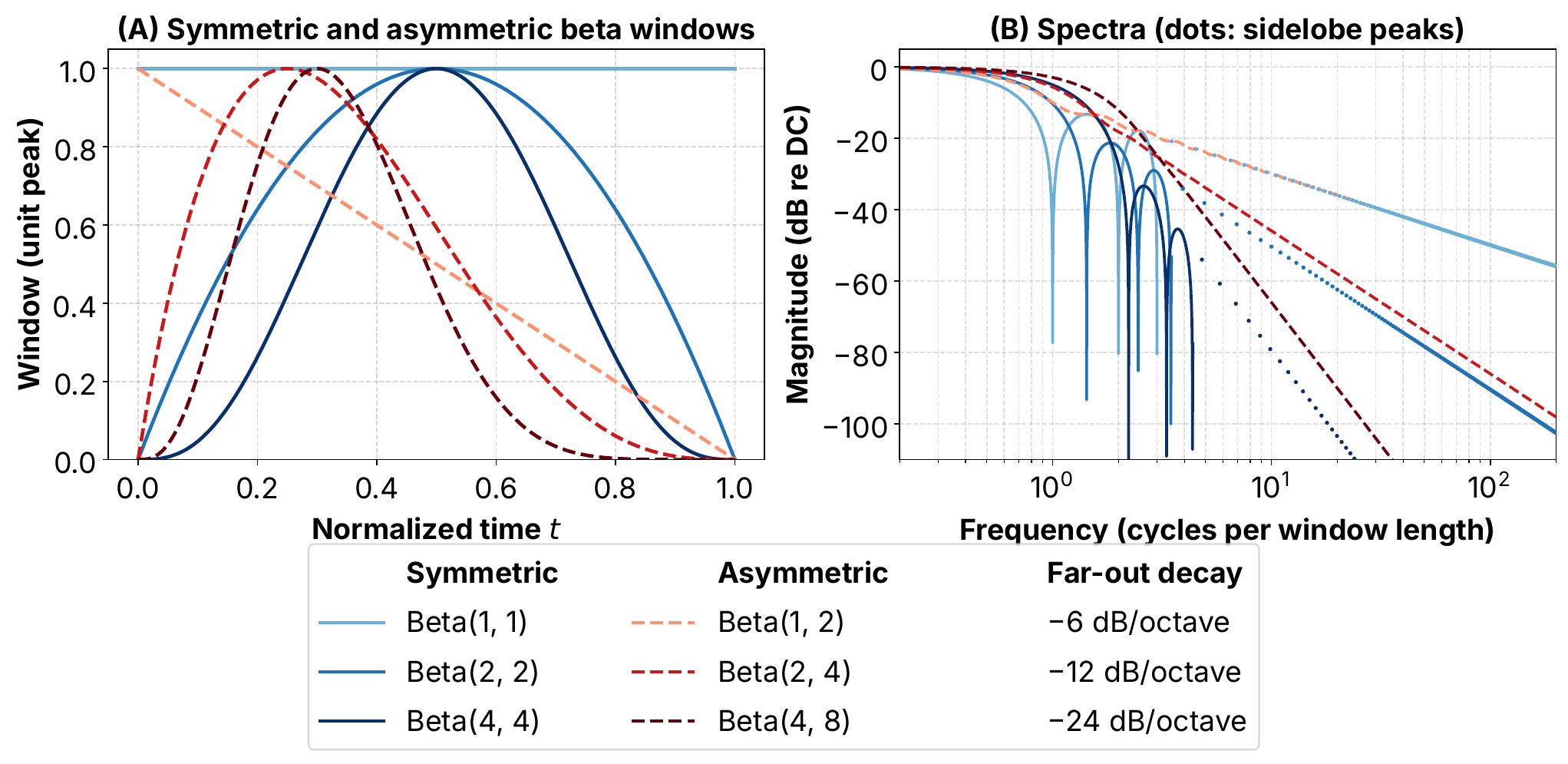}
\caption{{\bf Beta windows and their spectra.}  (A) Symmetric windows $\text{Beta}(\alpha, \alpha)$ for $\alpha = 1, 2, 4$ (the rectangular window, the Welch window, and its cube) and asymmetric windows $\text{Beta}(\alpha, 2\alpha)$ for $\alpha = 1, 2, 4$, normalized to unit peak; each row of the legend shares one far-out decay rate.  (B) Their continuous-time spectra in dB relative to DC, against frequency in bins (cycles per window length); the symmetric windows' spectra are drawn in full through the second sidelobe, and dots mark their sidelobe peaks beyond it, rather than tracing every null.  Each spectrum falls off at $-6\min(\alpha, \beta)$~dB/octave, set by the end at which the window reaches zero most abruptly.}
\label{fig:beta_examples}
\end{figure}

The beta density's two shape parameters $(\alpha, \beta)$ span familiar symmetric windows and causal asymmetric envelopes (see Fig.~\ref{fig:beta_examples}):
\begin{itemize}
    \item When $\alpha = \beta = 1$, the envelope is the rectangular window.
    \item When $\alpha = \beta = 2$, the envelope is the parabolic Welch window, which Welch proposed as a data window for averaged periodograms, noting that its spectral window is very close in shape to the ``hanning or cosine arch'' spectral window~\citep{welch1967use}.  His cosine arch is a half cycle of a cosine, $\sin \pi t$ on $[0, 1]$, the square root of what is now usually called the Hann window.  In harris's survey, the parabolic window is called the Riesz window~\citep{harris1978use}.  As a lag window for spectral estimation, its shape $1 - u^2$ appeared a decade earlier, among the kernels Parzen studied~\citep{parzen1957consistent,parzen1961mathematical}.
    \item When $\alpha = \beta = p + 1$, the envelope is the $p$th power of the Welch window.  As $p$ grows, these tapers approach Gaussians, yet they vanish at both ends for any $p > 0$, requiring no separate windowing step, so their spectra fall off at $-6(p + 1)$~dB/octave, not the $-6$~dB/octave of a truncated Gaussian.
    \item When $\alpha < \beta$, the envelope is asymmetric, with its peak moved earlier to match the fast onset and low latency of gammatones, and, if $\alpha > 1$, it still reaches zero without a step at either frame boundary.
    \item When $\alpha < 1$ or $\beta < 1$, the beta density is unbounded at the corresponding edge ($t = 0$ or $t = 1$, respectively).  We therefore do not admit such cases as windows or filter envelopes, and use $\alpha, \beta \ge 1$ throughout.
\end{itemize}

\paragraph{Main results.}  The case for betatones rests on their breadth and their simplicity.  One two-parameter family covers the symmetric windows of spectral analysis and Gabor filtering, from the rectangular window to near-Gaussian shapes, and the asymmetric, gammatone-like envelopes of auditory models, with a peak time set by the bandwidth.  The envelope needs no transcendental function beyond raising $t$ and $1 - t$ to powers (for integer exponents, it is a polynomial), and it reaches zero at both frame ends without a separate taper, so its spectrum decays at $-6\min(\alpha, \beta)$~dB/octave, not the $-6$~dB/octave of a truncated Gaussian, and its far-out leakage is comparable to that of Kaiser--Bessel and sine-power windows.  A betatone is designed in closed form, or exactly by root finding, for the bandwidth it must have, and where that bandwidth cannot be had, the design says so.  That matters for learnable frontends: no FIR filter of $L$ taps has a noise bandwidth below $f_s/L$, so on Moore's ERB scale the lowest channels of a frontend with 25~ms kernels at 16~kHz request bandwidths that no such filter can have (Section~\ref{sec:leaf}).  A LEAF-style truncated Gabor filter, whose $\sigma$ comes from the formula for the untruncated Gaussian, silently comes out wider than requested there (by up to 29\%), and also, by 2 to 11\%, in the next few channels, where the request is feasible; a betatone delivers the requested bandwidth wherever that is feasible, and an explicit, configurable floor where it is not.  Beta windows do not win on every measure: at the same 3~dB bandwidth, Kaiser--Bessel windows, discrete prolate spheroidal sequences, approximate confined Gaussians, and truncated Gaussians all have much lower near-in sidelobes (Section~\ref{sec:metrics}).

\subsection{Outline of the paper}
The rest of the paper is organized as follows.
\begin{itemize}
    \item In Section~\ref{sec:distributions}, we define the prototype densities and the discrete-time sampling convention, show examples of beta windows and their spectra, and show the time-domain impulse responses of the betatone family.
    \item In Section~\ref{sec:metrics}, we review window figures of merit, explain why harris's worst-case processing loss does not suit auditory filterbanks, and compare window families directly against 3~dB bandwidth.
    \item In Section~\ref{sec:betatones}, we develop the betatone filters: symmetric Gabor approximations, asymmetric gammatone approximations with bandwidth-dependent peak locations, betachirps, and beta-envelope all-pole, one-zero, and differentiated all-pole gammatone filters (APGF, OZGF, DAPGF).
    \item In Section~\ref{sec:filterbanks}, we construct illustrative 30-channel filterbanks, discuss the rectangular-window bandwidth limit (0.886 bins) and a configurable 1-bin bandwidth floor, and compare 3~dB bandwidth matching with ERB matching.
    \item In Section~\ref{sec:leaf}, we compare against LEAF-style truncated Gabor filters (401 taps, $f_s = 16$~kHz) initialized on the standard mel scale ($f_{\mathrm{break}} = 700$~Hz, matching 3~dB bandwidths) and on Moore's ERB scale ($f_{\mathrm{break}} = 228.8$~Hz, matching noise bandwidths to the auditory ERB), and show that 512-tap kernels can realize the ERB bandwidths exactly.
    \item In Section~\ref{sec:prior}, we relate betatones to prior methods: secondary tapers, variable-length kernels, and the asymmetric windows used for low-delay speech analysis, and note how windows, filters, and convolutional kernels differ in the direction of time.
    \item Finally, Section~\ref{sec:conclusions} summarizes the implications for auditory filterbanks and learnable audio frontends.
\end{itemize}
Several configurations appear, each for a reason.  The window comparisons and the 30-channel banks of Sections~\ref{sec:metrics} and~\ref{sec:betatones} use a generic DFT-even span $N = 400$ (25~ms at 16~kHz, so 1 bin is 40~Hz), with the 30 channels on a generalized mel scale whose break frequency is chosen so that channel 0 sits exactly at the 1-bin floor.  The comparisons of Section~\ref{sec:leaf} use LEAF's own 401-tap kernels (beta windows of span 402) and its 40 channels, on the mel scale with 3~dB bandwidths matched, as in LEAF, and on Moore's ERB scale with noise bandwidths matched to the auditory ERB; 512 taps is a length at which every channel of that ERB-scale bank can be realized exactly.  Section~\ref{sec:recipe} gives a short recipe for designing a betatone filter.

A Colab notebook that defines the filters, computes every number quoted here, and draws every figure accompanies this paper as an ancillary file.

\section{Distribution shapes and discrete-time formulation}
\label{sec:distributions}

\subsection{Continuous probability distributions}
The Gaussian density centered at $\mu$ with standard deviation $\sigma$ is
\begin{equation}
    p_{g,\mu,\sigma}(t) = \frac{1}{\sigma \sqrt{2\pi}} e^{-\frac{1}{2} \left(\frac{t - \mu}{\sigma}\right)^2} \, .
    \label{eq:gaussian_pdf}
\end{equation}
For symmetric filters on the unit interval $t \in [0, 1]$, the center is $\mu = 0.5$.

The gamma density with shape parameter $\gamma > 0$ and scale parameter $\theta = 1/(2\pi b)$, supported on time $\tau \ge 0$ in seconds, is
\begin{equation}
    p_{\gamma, b}(\tau) = \frac{(2\pi b)^\gamma}{\Gamma(\gamma)} \tau^{\gamma - 1} e^{-2\pi b \tau} \, ,
    \label{eq:gamma_pdf}
\end{equation}
where $\Gamma(\gamma) = \int_0^\infty u^{\gamma-1} e^{-u} du$ is the gamma function.

The beta density with shape parameters $\alpha > 0$ and $\beta > 0$, supported on $t \in (0, 1)$, is
\begin{equation}
    p_{\alpha,\beta}(t) = \frac{1}{\mathrm{B}(\alpha,\beta)} t^{\alpha - 1} (1 - t)^{\beta - 1} \, ,
    \label{eq:beta_pdf}
\end{equation}
where the normalizing factor is the beta function
\begin{equation}
    \mathrm{B}(\alpha,\beta) = \int_0^1 t^{\alpha - 1} (1 - t)^{\beta - 1} dt = \frac{\Gamma(\alpha)\Gamma(\beta)}{\Gamma(\alpha + \beta)} \, .
\end{equation}
The beta distribution is Pearson's type~I; its symmetric case, $\alpha = \beta$, is his type~II~\citep{pearson1895contributions}.
Its mode, mean, and variance are
\begin{equation}
    t_{\text{peak}} = \frac{\alpha - 1}{\alpha + \beta - 2} , \quad
    \mu_t = \frac{\alpha}{\alpha + \beta} , \quad
    \sigma_t^2 = \frac{\alpha\beta}{(\alpha+\beta)^2(\alpha+\beta+1)} \, ,
    \label{eq:beta_moments}
\end{equation}
where the subscripts mark $\mu_t$ and $\sigma_t$ as moments in normalized time $t$.
Throughout, we use $\alpha, \beta \ge 1$, with $t^0 = 1$ even at $t = 0$, so the envelope is unimodal and finite at both ends.  (The mode formula needs $\alpha + \beta > 2$, since the rectangular case, $\alpha = \beta = 1$, is flat.)

Envelopes used as filters need not integrate to one.  We normalize them instead to unit peak amplitude, so that $\max_t w(t) = 1$.  Fig.~\ref{fig:beta_examples} shows examples normalized this way.

\subsection{Time and frequency mapping}
We sample windows in the standard way set out by \citet{harris1978use}: a continuous window $w(t)$, defined on normalized time $t \in [0, 1]$, is sampled as
\begin{equation}
    w[n] = w(n/N) \, .
\end{equation}
Taking $0 \le n \le N$ gives a sequence of length $N + 1$, symmetric about $n = N/2$ for a symmetric window.  Dropping the last sample gives the sequence of length $N$ that harris calls DFT-even, ``a conventional even sequence with the right end point removed,'' whose missing end point is the first sample of the next period when the DFT treats the frame as periodic; window functions in SciPy (\texttt{sym=False}) and Matlab (the \texttt{\textquotesingle periodic\textquotesingle} option) generate this form.  We call $N$ the \emph{span}.  The beta window is $w(t) \propto t^{\alpha-1}(1-t)^{\beta-1}$, sampled at $t = n/N$.

Unless stated otherwise, we use the DFT-even form with span $N = 400$ at $f_s = 16$~kHz, so the frame lasts $T = N/f_s = 25$~ms and one bin is $\Delta f = f_s/N = 40$~Hz.  Throughout, $\tau$ is time in seconds and $t = \tau/T \in [0, 1]$ is normalized time in the frame.  Restricting our designs to $\alpha, \beta > 1$ to avoid abrupt steps at either end, we have $w(0) = w(1) = 0$, so the first tap $w[0]$ is zero, as is the omitted tap $w[N]$, and the sampled beta window, like a betatone FIR filter built on it, has $N - 1 = 399$ nonzero taps.

LEAF~\citep{zeghidour2021leaf} uses 401-tap Gabor kernels on $m = -200, \dots, 200$ samples, with both end taps nonzero.  For the comparisons with LEAF, we sample beta envelopes on a span of $N = 402$ and keep the 401 nonzero taps $n = 1, \dots, 401$, so the envelope's zeros fall at $\pm 201$ samples, just outside the kernel.  This is how Welch sampled his parabolic window: $L$ taps, with its zeros one tap beyond each end~\citep{welch1967use}.
In the LEAF comparisons, we quote bandwidths in Hz or in bins of the kernel's own length, $f_s/401 = 39.9$~Hz, the unit of the 401-tap rectangle's limit and of the $f_s/L$ bound; the 1-bin floor is 39.9~Hz.  Zero-padding a kernel, at either end, leaves its magnitude response unchanged, so these are properties of the 401 taps, not of a DFT size.

\subsection{The betatone family in the time domain}
\begin{figure}[tbp]
\centering
\includegraphics[width=\linewidth]{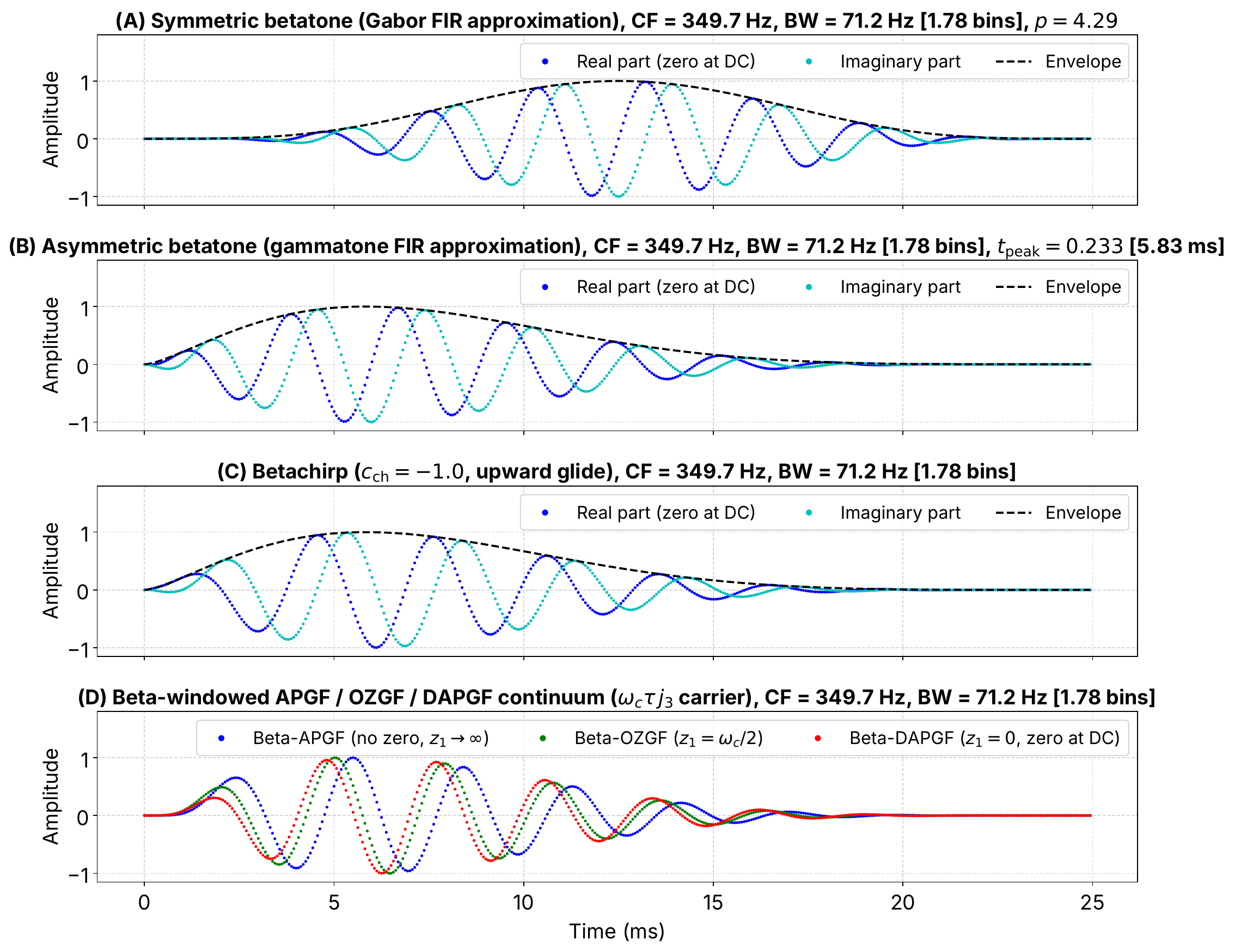}
\caption{{\bf Impulse responses of the betatone family (span $N = 400$ at $f_s = 16$~kHz; channel 6 of the illustrative filterbank of Section~\ref{sec:illustrative_fb}: center frequency $f_c = 349.7$~Hz, 3~dB bandwidth 71.2~Hz = 1.78 bins).}  Dots are the FIR taps.
(A) \textbf{Symmetric betatone (Gabor approximation)}: power-of-Welch envelope with $p = 4.29$ ($\alpha = \beta = 5.29$), with the carrier phase chosen to make the real part odd about the center, which puts the DC response of the real filter exactly at zero.
(B) \textbf{Asymmetric betatone (gammatone approximation)}: envelope peak at $t_{\text{peak}} = 0.233$ (5.83~ms), $\alpha = 2.51$, $\beta = 5.96$, with the carrier phase chosen to put the DC response of the real filter at zero.
(C) \textbf{Betachirp}: the same envelope with an added phase term $c_{\text{ch}} \ln(t/t_{\text{peak}})$ with $c_{\text{ch}} = -1$; the instantaneous frequency rises from 302~Hz at 3.3~ms through 322~Hz at the envelope peak (5.8~ms) to 343~Hz at the end of the frame.
(D) \textbf{Beta-windowed APGF, OZGF, and DAPGF} (Section~\ref{sec:betachirp_apgf}): beta envelope times the spherical Bessel carrier $\omega_c \tau\, j_3(\omega_c \tau)$ with $\omega_c = 2\pi f_c$, followed by a two-tap zero at $s = -z_1$: none ($z_1 \to \infty$, APGF), $z_1 = \omega_c/2$ (OZGF), and $z_1 = 0$ (DAPGF, zero at DC).}
\label{fig:impulse_responses}
\end{figure}

Fig.~\ref{fig:impulse_responses} shows impulse responses of the betatone family for one channel of the filterbanks described below.  By modulating sinusoidal or chirped carriers with symmetric or asymmetric beta envelopes, the family spans symmetric Gabor-like filters, low-latency gammatone-like filters, betachirps, and beta-windowed versions of the all-pole and one-zero gammatone filters.

\section{Window metrics: beyond worst-case processing loss}\label{sec:metrics}
\label{sec:window_metrics}

\subsection{The classical DFT perspective: worst-case processing loss}
In discrete Fourier transform (DFT) harmonic analysis, finite observation frames cause spectral leakage~\citep{harris1978use}, and choosing a window has meant balancing main-lobe width against sidelobe suppression.  In his 1978 survey, fred harris compared windows using several figures of merit:
\begin{itemize}
    \item \textbf{Equivalent noise bandwidth (ENBW)}: The bandwidth of an ideal rectangular filter that passes the same white-noise power as the window.  In DFT bins ($f_s/N$),
    \begin{equation}
        \text{ENBW} = N \frac{\sum_{n=0}^{N-1} w^2[n]}{\left( \sum_{n=0}^{N-1} w[n] \right)^2} \, .
        \label{eq:enbw}
    \end{equation}
    By the Cauchy--Schwarz inequality, $\text{ENBW}$ is at least 1, with equality only for the rectangular window (for a window with $w[0] = 0$, such as a beta window with $\alpha, \beta > 1$, the bound is $N/(N - 1)$, as only $N - 1$ taps are nonzero).  A tapered window's wider noise bandwidth costs output signal-to-noise ratio (SNR) for a tone centered on a bin, a processing loss of $10 \log_{10}(\text{ENBW})$~dB.
    \item \textbf{Scalloping loss}: When a tone falls midway between two bins, at an offset of $\Delta f = \frac{1}{2} \frac{f_s}{N}$, the coherent output drops from $W(0) = \sum w[n]$ to $|W(\pi/N)|$:
    \begin{equation}
        \text{Scalloping loss (dB)} = 20 \log_{10}\left( \frac{\sum_{n=0}^{N-1} w[n]}{\left| \sum_{n=0}^{N-1} w[n] e^{-j \pi n / N} \right|} \right) \, .
        \label{eq:scalloping_loss}
    \end{equation}
    It is $20 \log_{10}(\pi/2) \approx 3.92$~dB for the rectangular window, and smaller for tapered windows (1.42~dB for Hann).
    \item \textbf{Worst-case processing loss (WCPL)}: The sum of the processing loss at bin center and the scalloping loss.  It is the worst-case reduction in the SNR (in dB) of a single DFT bin's output (tone power over expected noise power, for a tone in white noise), relative to a matched filter of the same length at the tone's frequency, which occurs when the tone falls halfway between bins:
    \begin{align}
        \text{WCPL (dB)} &= 10 \log_{10}(\text{ENBW}) + \text{Scalloping loss (dB)} \nonumber \\
                         &= 10 \log_{10}\left( \frac{N \sum_{n=0}^{N-1} w^2[n]}{\left| \sum_{n=0}^{N-1} w[n] e^{-j \pi n / N} \right|^2} \right) .
        \label{eq:wcpl}
    \end{align}
\end{itemize}

In radar and sonar spectrum analysis, DFT bins were fixed and target tones arrived at unknown frequencies, so a window with good on-bin gain but severe scalloping (the rectangular window, WCPL 3.92~dB) was as undesirable as a heavily tapered window with a wide noise bandwidth.  The worst-case processing loss of the windows harris examined lay between 3.0 and 4.3~dB, with good windows at most about 3.75~dB and those above 3.8~dB very poor; his Figure~12 plots highest sidelobe level against WCPL, with the good windows in the lower left corner.  For detecting single tones in broadband noise, he found that nearly any window but the rectangle would do, with differences under 0.7~dB among good windows~\citep{harris1978use}.

\begin{table}[!t]
\centering
\small
\caption{{\bf Figures of merit for sound-analysis filterbanks vs.\ classical DFT measures.}}
\label{tab:auditory_metrics}
\begin{tabular}{>{\raggedright\arraybackslash}p{2.5cm}>{\raggedright\arraybackslash}p{2.0cm}>{\raggedright\arraybackslash}p{4.0cm}>{\raggedright\arraybackslash}p{6.3cm}}
\toprule
\textbf{Metric} & \textbf{Classical DFT focus} & \textbf{Role in sound analysis} & \textbf{Beta / betatone behavior} \\
\midrule
\textbf{Far-out leakage and asymptotic fall-off} & Peak sidelobe level near the main lobe & Strong energy far from a channel's center (upper formants or fricatives above a low-frequency channel) should not leak into a channel carrying weak energy of its own. & No boundary step for $\alpha, \beta > 1$; asymptotic decay $-6\min(\alpha, \beta)$~dB/octave, e.g.\ $-8.4$~dB/octave at the 1-bin floor (${p = 0.39}$), $-12$~dB/octave for Welch, $-18$~dB/octave for $\min(\alpha,\beta) = 3$.  Distance-weighted leakage (Fig.~\ref{fig:bw3db_tradeoff}B) comparable to Kaiser--Bessel and sine powers, lower than truncated Gaussians; higher near-in sidelobes than truncated Gaussians.  \\
\midrule
\textbf{Skirt shape} & Noise-bandwidth indicator, 4.0 to 5.5\% for good windows & Auditory filter skirts fall much more slowly than a Gaussian's~\citep{patterson1976auditory}. & Indicator minimum 3.75\% at $p = 1.35$, rising toward the Gaussian's 6.45\% (Fig.~\ref{fig:bw3db_tradeoff}C); 12.5\% in the widest asymmetric channel, near the gammatone's 12.85\%.  \\
\midrule
\textbf{Time--frequency concentration} & Equivalent noise bandwidth (ENBW) & Resolving fast onsets (clicks, plosives) while separating harmonics. & $\sigma_t \cdot BW_{3\text{dB}}$ ($\sigma_t$ the standard deviation of the window as a density in $t$, $BW_{3\text{dB}}$ in bins) ranges from 0.256 (rectangular) to 0.265 (Gaussian limit) as $p$ increases.  \\
\midrule
\textbf{Temporal asymmetry and latency} & Ignored (assumed symmetric) & Lower latency in streaming audio; matching auditory-nerve onsets. & Asymmetric beta ($\alpha < \beta$) moves the peak earlier, e.g.\ to 5.8~ms instead of 12.5~ms in a 25~ms frame (Fig.~\ref{fig:impulse_responses}B).  \\
\midrule
\textbf{DC rejection} & Ignored in window theory & Removing offsets, drift, and sub-audible rumble. & Exact zero at DC for the real filter, by odd symmetry or by choice of carrier phase; or by a differentiating zero (DAPGF).  \\

\bottomrule
\end{tabular}
\end{table}

\subsection{Why worst-case processing loss does not fit sound-analysis filterbanks}
WCPL suits fixed-grid DFT tone detection, but not sound-analysis filterbanks such as gammatone banks, betatone banks, and learnable frontends~\citep{zeghidour2021leaf}:
\begin{enumerate}
    \item \textbf{Free channel placement}: In a DFT, channel frequencies are multiples of $\Delta f = f_s / N$, and adjacent bins cross at levels set by the window ($-3.9$~dB for rectangular, $-1.4$~dB for Hann).  In an auditory filterbank, center frequencies and spacings are free design choices; channels can be spaced on ERB or logarithmic scales with whatever overlap is wanted, so scalloping between bins is not a property of the window.
    \item \textbf{Real sounds, not isolated tones}: Speech, music, and environmental sounds are made of wideband pulses, noise, and time-varying resonances.  How much an isolated tone drops halfway between two arbitrary frequencies says little about a filterbank's ability to preserve and represent speech cues such as formants and onsets.
\end{enumerate}

\subsection{Window figures of merit for sound analysis}
For auditory and sound-analysis filterbanks, envelopes should instead be judged on dynamic range, time--frequency compactness, latency, and baseline drift.  Table~\ref{tab:auditory_metrics} summarizes these and compares them with classical DFT measures.

\subsection{Trade-offs against 3~dB bandwidth}
Rather than combining coherent gain and scalloping into WCPL, we compare window families directly against their \textbf{3~dB main-lobe bandwidth} ($BW_{3\text{dB}}$, in DFT bins): for a given half-power width, how low are the sidelobes, how much energy leaks far away, and how much does the noise bandwidth exceed the 3~dB bandwidth?
Fig.~\ref{fig:bw3db_tradeoff} compares window families on these three measures:

\begin{figure}[tbp]
\centering
\includegraphics[width=\linewidth]{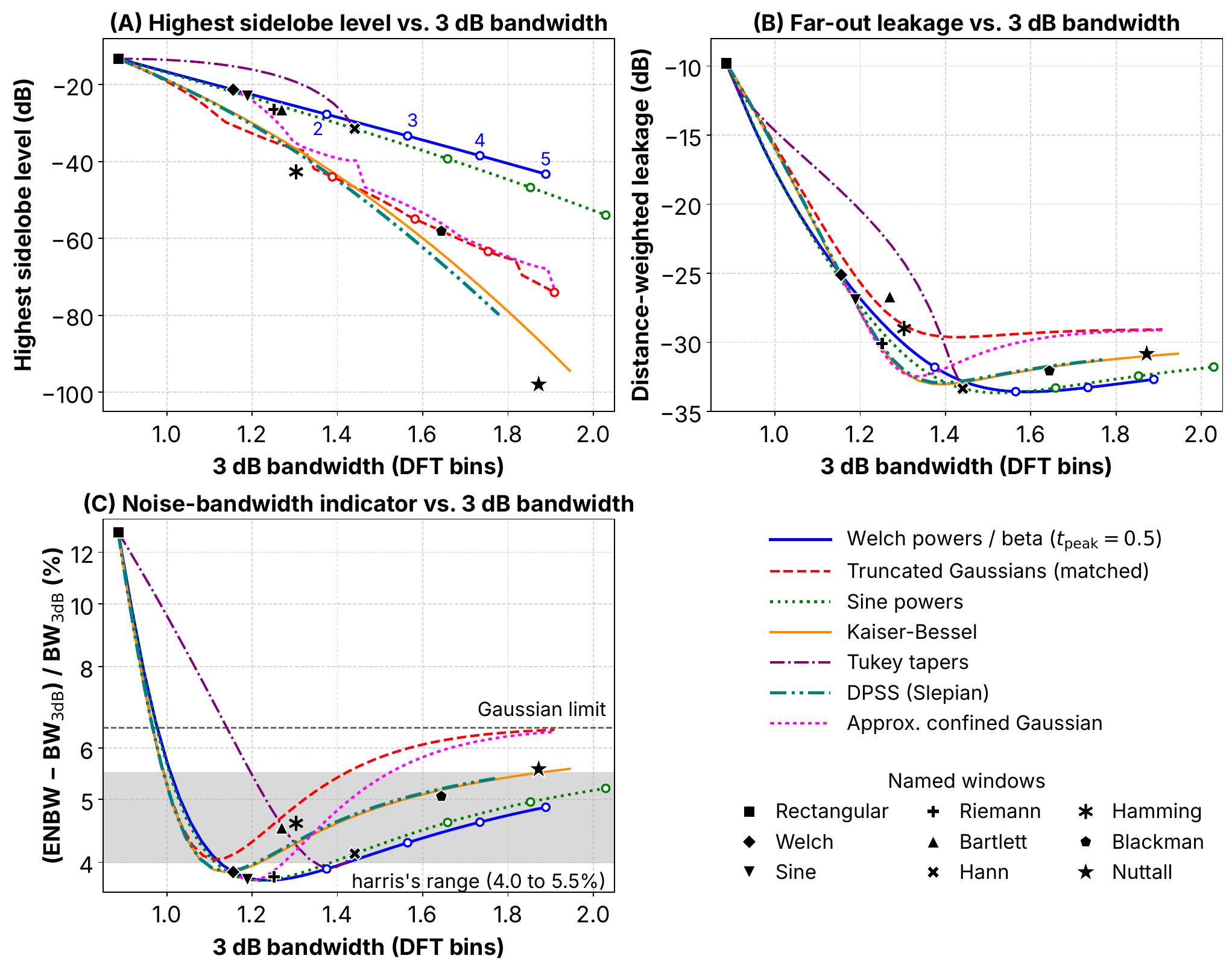}
\caption{{\bf Window trade-offs against 3~dB main-lobe bandwidth in DFT bins (span $N = 400$, DFT-even).}  Beta and sine-power windows sweep $p$ from 0 to 5, with truncated Gaussians and (for $p \ge 1$) approximate confined Gaussians matched to the betas in second moment; Kaiser--Bessel windows sweep $\alpha_{\text{K}} = \beta_{\text{K}}/\pi$ from 0 to 4, DPSS the time--half-bandwidth product from 0.01 to 3.4, and Tukey windows the taper fraction from 0 to 1.  Black symbols mark named windows (keyed in the legend); open circles mark $p = 2$ to 5 on the betas and sine powers (equal $p$, equal asymptotic decay) and, in A, on the matched truncated Gaussians.
(A) Highest sidelobe level beyond the 3~dB cutoff.
(B) Distance-weighted leakage beyond one 3~dB bandwidth from the center, Eq.~\eqref{eq:dist_leakage}; above about 1.45 bins, the betas and sine powers are lowest.
(C) harris's noise-bandwidth indicator, $(\text{ENBW} - BW_{3\text{dB}})/BW_{3\text{dB}}$, on a logarithmic scale, with his 4.0 to 5.5\% range for good windows shaded and the Gaussian limit (6.45\%) marked; truncated and approximate confined Gaussians leave his range above about 1.43 and 1.54 bins.}
\label{fig:bw3db_tradeoff}
\end{figure}

\begin{enumerate}
    \item \textbf{Highest sidelobe level vs.\ 3~dB bandwidth}
    (Fig.~\ref{fig:bw3db_tradeoff}A).
    The rectangular window is at (0.886 bins, $-13.3$~dB).  As $p$ in the power-of-Welch window $[t(1 - t)]^p$ increases from 0 to 4, its highest sidelobe falls smoothly from $-13$~dB to $-38.5$~dB.  Truncated Gaussians matched in second moment (each with $\sigma$ chosen so that its sampled, truncated envelope, treated as a density on the same grid, has the same second moment about the center as the beta window) have considerably lower highest sidelobes at nearly the same bandwidth ($-44$~dB vs.\ $-28$~dB at $p = 2$; the matched pairs differ in 3~dB bandwidth by at most 1.2\%, and comparing at equal bandwidth instead changes the quoted differences by at most 0.9~dB), and the Hamming window reaches $-43$~dB at 1.30 bins by cancelling its first sidelobe, but both keep a boundary step, so their asymptotic fall-off is $-6$~dB/octave.  Kaiser--Bessel windows, discrete prolate spheroidal sequences, and approximate confined Gaussian windows (discussed below) also have much lower highest sidelobes than beta windows of the same bandwidth.

    \item \textbf{Far-out leakage vs.\ 3~dB bandwidth}
    (Fig.~\ref{fig:bw3db_tradeoff}B).
    Far-out leakage matters in practice: in speech recognition experiments, \citet{rozman2007using} found that windows with lower far-out sidelobes made recognizers more robust to additive noise and lowpass channel distortion.  To measure energy that leaks to distant channels, we weight the power spectrum beyond $f_0 = BW_{3\text{dB}}$, one full 3~dB bandwidth from the center frequency, by $(f/f_0)^{1/2} - 1$, which is zero at $f_0$, rises linearly just above it, and grows as the square root of frequency far out:
    \begin{equation}
        \text{Leakage} = 10 \log_{10} \frac{\int_{f_0}^{N/2} \bigl((f/f_0)^{1/2} - 1\bigr) |W(f)|^2 \, df}{\int_0^{N/2} |W(f)|^2 \, df} \, ,
        \label{eq:dist_leakage}
    \end{equation}
    where $f$ and $f_0$ are in DFT bins and the integrals run to the Nyquist frequency, $N/2$ bins.  We evaluate them on the DTFT of the window, zero-padded to 65{,}536 points (about 164 per bin), so the values in Fig.~\ref{fig:bw3db_tradeoff}B are for $N = 400$.  Starting at $f_0$ excludes most of the main-lobe energy, but for wider windows the main lobe extends well past $f_0$ (to its first zero at 2 bins for Hann and 3 bins for Blackman), and its skirt dominates the measure, so each family's leakage has a minimum.  The weight's square-root growth makes the measure converge as $N \to \infty$ even for windows with a boundary step, whose $|W(f)|^2$ falls only as $f^{-2}$; with linear weighting, their values would grow like $\ln N$.

    Starosielec and H\"agele~\citep{starosielec2014discrete} measure a window instead by its RMS time--bandwidth product $\Delta_t \Delta_\omega$, where $\Delta_t$ and $\Delta_\omega$ are the RMS widths of $|w|^2$ in time and of $|W|^2$ in frequency (their $\sigma_t$ and $\sigma_\omega$; our $\sigma_t$ is the standard deviation of $w$ itself), and they find the windows that minimize $\Delta_\omega$ for a given $\Delta_t$, the confined Gaussians.  Their RMS bandwidth weights the power spectrum by $\omega^2$, so it is also a measure of far-out leakage, with a much stronger weight than ours: in continuous time, it is infinite for any window with a boundary step.  For discrete windows, they integrate only over the Nyquist band, so a step contributes an amount that grows with $N$.  A Gaussian truncated beyond its three-sigma point, harris noted, should be a good approximation to minimum time--bandwidth~\citep{harris1978use}.  On Starosielec and H\"agele's measure, the truncated Gaussian is the best of the traditional windows only for $\Delta_t \lesssim 0.101N$, which is truncation beyond $3.5\sigma$ (a 3~dB bandwidth above about 1.85 bins, ends below 0.0022, or $-53$~dB), since $\Delta_t$ is $\sigma/\sqrt{2}$; at $3\sigma$ ($\Delta_t = 0.118N$, ends at 0.011, or $-39$~dB), it is already in the range $\Delta_t \gtrsim 0.11N$ where they find it falls behind most of them.  The variance-matched Gaussians of Fig.~\ref{fig:bw3db_tradeoff} enter the first range only for $p \gtrsim 4.6$, and even there our measure ranks them below the beta windows, because $\Delta_\omega$ is dominated by the main lobe unless the step is large, while our measure excludes the main lobe within $f_0$.  For the power-of-Welch windows, the RMS bandwidth is finite only for $p > 1/2$; in continuous time, $(\Delta_t \Delta_\omega)^2$ is $p(4p + 1)/(2(2p - 1)(4p + 3))$, which gives 0.598 for the Welch window, 0.522 at $p = 2$, and 0.504 at $p = 5$, approaching the Gaussian's 1/2, while the sine window, the confined Gaussians' wide limit, has 0.568.
    Beta windows reach a minimum of $-33.6$~dB near 1.60 bins.  They are 0.3 to 1.8~dB lower than matched truncated Gaussians for $p \le 1.5$ and 2.2 to 4.3~dB lower for $p \ge 2$, and they are within 0.8~dB of the sine powers (including Hann).  The window harris calls the Riemann window~\citep{harris1978use}, the central lobe of the sinc function, also known as the Lanczos or sinc window, also reaches zero with a finite, nonzero slope and so also decays at $-12$~dB/octave; at its 3~dB bandwidth, 1.25 bins, it has 1.5~dB less far-out leakage and a 2.3~dB lower highest sidelobe than the beta window of the same bandwidth ($p = 1.42$).  There is also a hint of a Lanczos family of powers of the sinc lobe, $\operatorname{sinc}^L(x)$ on $-1 \le x \le 1$, with $\operatorname{sinc}(x) = \sin(\pi x)/(\pi x)$: Proakis and Manolakis give that formula for $L > 0$, without a source and with only a plot of the case $L = 1$~\citep{proakis2007digital}, and Doerry, following them, computes spectra numerically for $L = 1$ to 4, noting that they are not readily calculated in closed form~\citep{doerry2017catalog}.  These powers decay at $-6(L + 1)$~dB/octave, like beta windows with $p = L$, but the sinc lobe is flatter at its center than the parabola, so equal bandwidth takes a smaller power.  At 1.56 bins, the square of the sinc lobe has a highest sidelobe of $-39.6$~dB, against $-33.2$~dB for the beta window with $p = 2.97$, and nearly the same far-out leakage ($-33.4$ against $-33.6$~dB), but it decays at only $-18$~dB/octave rather than about $-24$.  Kaiser--Bessel windows, the discrete prolate spheroidal sequences (DPSS, Slepian windows) that they approximate~\citep{slepian1978prolate}, and approximate confined Gaussians~\citep{starosielec2014discrete}, which are Gaussians corrected to vanish at the frame ends, are up to 2.3~dB lower than beta windows between about 1.15 and 1.45 bins, but higher above that, where, as noted above, the measure also reflects each main lobe's skirt beyond $f_0$.  This ordering does not hinge on the square-root weight.  Compared at equal 3~dB bandwidth from 1.6 to 2.5 bins, with no weight (the plain power fraction beyond $f_0$), the square-root weight, or the linear weight $(f/f_0) - 1$, beta windows stay within 0.4~dB of the sine powers, 0.6 to 1.7~dB below Kaiser--Bessel windows and DPSS, and 1.3 to 4.4~dB below truncated Gaussians (0.9 to 4.4~dB from 1.6 to 3 bins).  At 1.3 bins, Kaiser--Bessel windows and DPSS lead by about 2~dB under the square-root weight but are within 0.6~dB of the betas under the other two.

    \item \textbf{Noise-bandwidth indicator vs.\ 3~dB bandwidth}
    (Fig.~\ref{fig:bw3db_tradeoff}C).
    In his 1978 survey, harris also proposed a single-number indicator of overall window quality: the excess of the equivalent noise bandwidth over the 3~dB bandwidth, relative to the 3~dB bandwidth, $(\text{ENBW} - BW_{3\text{dB}})/BW_{3\text{dB}}$.  He found it between 4.0 and 5.5\% for all the good windows he examined, with values outside that range indicating either a wide main lobe or high sidelobes~\citep{harris1978use}.  On our grid ($N = 400$), it is 4.1\% for Hann, 4.6\% for Hamming, 5.1\% for Blackman, and 12.9\% for the rectangular window.  Power-of-Welch windows are inside harris's range for $0.42 \le p \le 0.87$ and $2.2 \le p \le 9.7$, and slightly below it in between, with a minimum of 3.75\% at $p = 1.35$ (1.24 bins); for very large $p$ they approach the Gaussian's value, $\sqrt{\pi}/(2\sqrt{\ln 2}) - 1$, or 6.45\%.  Falling below harris's range is not a defect.  Relative to $BW_{3\text{dB}}$, the indicator is the sum of a main-lobe term (the main lobe's power beyond its half-power points, less its shortfall inside them), which grows with $p$ from 1.8\% for the rectangular window toward the Gaussian's 6.45\%, and the power beyond the first null, which falls from 11\% to 0.8\% at $p = 1$ and 0.14\% at $p = 2$; their sum is smallest where the main lobe is still nearly as boxy as a sinc but the sidelobes carry little power.  The indicator thus tracks sidelobe power, not sidelobe level: the Welch window ($p = 1$) scores 3.9\%, below Hamming's 4.6\%, although its highest sidelobe ($-21$~dB) is 21~dB higher (Fig.~\ref{fig:bw3db_tradeoff}A).  Truncated Gaussians matched in second moment leave the range above $p \approx 2.2$ (6.0\% at $p = 3$, 6.3\% at $p = 4$), heading for 6.45\%.
\end{enumerate}

\paragraph{What matters for auditory filters.}  All three measures come from DFT analysis, where the task is to detect and resolve narrowband tones.  Auditory filters are judged differently: their bandwidth is conventionally measured as an ERB (a noise bandwidth), and their skirts fall much more slowly than a Gaussian's~\citep{patterson1976auditory}.  Since harris's indicator is the ratio of a filter's noise bandwidth (its ERB) to its 3~dB bandwidth, minus one, an auditory-like filter is expected to fall well outside his range: for the 4th-order gammatone in continuous time, without truncation, it is 12.85\% (Section~\ref{sec:bw_matching}).  Far-out leakage still matters, since strong energy far from a channel's center should not leak into a channel carrying weak energy of its own (Table~\ref{tab:auditory_metrics}), and so do the temporal asymmetry and latency that the asymmetric betatones of Section~\ref{sec:asymmetric_gammatone} provide.

\section{Betatone filter formulations and auditory filterbanks}\label{sec:betatones}
\label{sec:filter_formulations}

\subsection{Symmetric betatones: Gabor approximations}
\label{sec:symmetric_gabor}

For a symmetric envelope, let $\alpha = \beta = p + 1$ with $p \ge 0$; the beta window on the interval $[0, 1]$ is then
\begin{equation}
    w(t) = [4t(1 - t)]^p = \left[ 1 - 4\left( t - \tfrac{1}{2} \right)^2 \right]^p \, ,
    \label{eq:welch_power}
\end{equation}
the symmetric Pearson type~II distribution, i.e.\ powers of the Welch (parabolic) window.  In kernel density estimation, the same family appears, centered at 0, as the polynomial kernels $(1 - x^2)^p$: uniform ($p = 0$), Epanechnikov ($p = 1$), biweight or quartic ($p = 2$), and triweight ($p = 3$)~\citep{silverman1986density,hardle1991smoothing}, which approach the Gaussian kernel as $p \to \infty$ (\citealp{hansen2005exact}; all are second-order kernels in his sense, being nonnegative).  In antenna design, the Welch window appears as the parabolic aperture illumination (the $\Delta = 0$ case of ``parabolic on a pedestal,'' $1 - (1 - \Delta)x^2$), alongside the cosine powers $\cos^n(\pi x/2)$, our sine powers, in Silver's 1949 handbook~\citep{silver1949microwave}.  In Fourier-transform spectroscopy, the biweight is the Connes apodizing function~\citep{anterrieu2002apodization}, and Norton and Beer's apodizing functions are weighted sums of integer powers of the Welch window~\citep{norton1976new}.  In computer graphics, shape functions $(1 - d^2/p)^p$, Welch powers in $d/\sqrt{p}$, with $d$ proportional to the distance between two unit direction vectors and $p$ a power of two (so they can be computed by repeated squaring, and taken as zero for $d^2 > p$), have been used as finite-support approximations to the Gaussian-like Phong highlight $\cos^n\alpha \approx \exp(-n\alpha^2/2)$, approaching a Gaussian as $p$ grows~\citep{lyon1993phong}.

Expanding $\ln w(t)$ about the peak at $t = 1/2$,
\begin{equation}
    \ln w(t) = p \ln\left[ 1 - 4\left(t - \tfrac{1}{2}\right)^2 \right] = -4p \left(t - \tfrac{1}{2}\right)^2 - 8p \left(t - \tfrac{1}{2}\right)^4 - \cdots \, ,
\end{equation}
and matching the quadratic term to a Gaussian exponent $-(t - 1/2)^2 / (2\sigma_{\mathrm{local}}^2)$ gives a peak-curvature variance $\sigma_{\mathrm{local}}^2 = 1/(8p)$.  We instead parameterize by the exact variance of $\text{Beta}(p+1, p+1)$,
\begin{equation}
    \sigma_t^2 = \frac{1}{4(2p + 3)} = \frac{1}{8p + 12} \, ,
    \label{eq:beta_sym_variance}
\end{equation}
which approaches $1/(8p)$ for large $p$ and remains exact down to the rectangular window, $p = 0$ ($\sigma_t^2 = 1/12$).

Unlike a truncated Gaussian, the beta envelope vanishes at both boundaries for every $p > 0$.  Its Fourier transform has a closed form.  We center the envelope with $x = 2t - 1 \in [-1, 1]$, which makes it even, so its transform is real, as in the antenna and harmonic-analysis literature cited below; on $[0, 1]$, the transform differs only by the linear-phase factor $e^{-j\pi f}$.  Normalized to unity at DC,
\begin{equation}
    \frac{\int_{-1}^{1} (1 - x^2)^p \, e^{-j\omega x} \, dx}{\int_{-1}^{1} (1 - x^2)^p \, dx} = \Lambda_{p + 1/2}(\omega) , \qquad \Lambda_\nu(u) = \Gamma(\nu + 1) \left( \frac{2}{u} \right)^{\nu} J_\nu(u) \, ,
    \label{eq:welch_fourier_spectrum}
\end{equation}
with $\omega = \pi f$ for $f$ in bins and $J_\nu$ the Bessel function of the first kind; the denominator is $\mathrm{B}(\tfrac{1}{2}, p + 1)$.  For $p = 0$, Eq.~\eqref{eq:welch_fourier_spectrum} is the sinc function, $\sin\omega/\omega$, and for $p = 1$, its square is the power spectrum Welch gave for his parabolic data window~\citep{welch1967use}.

The $\Lambda_\nu$ are the ``lambda functions'' long used in antenna theory: Silver's handbook gives the pattern of a circular aperture with illumination $(1 - r^2)^p$, for $p = 1, 2, \ldots$, as $\Lambda_{p+1}(u)$~\citep{silver1949microwave}, and Eq.~\eqref{eq:welch_fourier_spectrum} is its one-dimensional, half-integer-order counterpart.  The same shape appears in harmonic analysis, applied in frequency rather than time.  Bochner's spherical Riesz means of order $\delta$ weight a multiple Fourier series by $(1 - |\xi|^2/R^2)^\delta$ for $|\xi| \le R$; he first announced them with the linear factor $(1 - |\xi|/R)^\delta$~\citep{bochner1935summation}, then adopted the squared one as more convenient, since its kernel is a Bessel function~\citep{bochner1936summation}.  Studied further by \citet{stein1958localization}, these are now called Bochner--Riesz means~\citep[ch.~IX, \S 2.2]{stein1993harmonic}, and in one dimension their kernel is, up to scaling, Eq.~\eqref{eq:welch_fourier_spectrum} with $p = \delta$.  These means may be why harris's survey calls the parabolic window the Riesz window~\citep{harris1978use}.

Since $J_{p+1/2}(\omega)$ decays as $\omega^{-1/2}$, the spectrum decays as $|f|^{-(1+p)}$, i.e.\ at $-6(1+p) = -6\min(\alpha, \beta)$~dB/octave.  For $0 < p < 1$, as at the 1-bin floor discussed below ($p = 0.39$, $-8.4$~dB/octave), the envelope is continuous with an infinite slope at the ends.  At $p = 1$ (the Welch window), the slope at the ends is finite but nonzero, and the decay is $-12$~dB/octave.  The first derivative also vanishes at the ends for $p > 1$, and the decay reaches $-18$~dB/octave at $p = 2$.  Sums of cosines such as the Hann and Blackman windows, by contrast, can only step through asymptotic decay rates of $-6$, $-18$, $-30$, \dots~dB/octave, set by the lowest-order derivative that is discontinuous at the ends~\citep{nuttall1981some}; the beta family fills in the rates continuously, from $-6$~dB/octave for the rectangle upward.  These are continuous-time rates.  A sampled window follows them only until its spectrum levels off toward the Nyquist frequency, and for $1 < \min(\alpha, \beta) < 2$ its first nonzero tap is not small (0.17 of the peak at $p = 0.39$ with $N = 400$), so it approaches its continuous-time rate gradually; Section~\ref{sec:prior} shows a 240-sample case.

\paragraph{Bandwidth design.}  The time--bandwidth product $c = \sigma_t \cdot BW_{3\text{dB}}$ (with $BW_{3\text{dB}}$ in bins) varies only slightly with $p$, from $0.886/\sqrt{12} = 0.2557$ for the rectangular window to $\sqrt{\ln 2}/\pi = 0.2650$ in the Gaussian limit, so using $c = 0.26$ is generally close enough, within $2\%$.  The variation is small because matching the variance matches the curvature of the spectrum at DC: to second order in $u$, $\Lambda_\nu(u)$ is approximately $\exp(-u^2/(4(\nu + 1)))$, which gives $c = \sqrt{\ln 2}/\pi$ for every $p$, because the half-power point is at $u = \pi BW_{3\text{dB}}/2$, with $BW_{3\text{dB}}$ in bins, and $4(\nu + 1)$ is $4p + 6$, which equals $1/(2\sigma_t^2)$.  Fitting the small remainder as a function of the target bandwidth $B$ in bins gives $c(B) \approx \sqrt{\ln 2}/\pi - 0.0130/(B^2 + 0.613)$, which brings the error to 0.01\% above 1.1 bins and about 0.2\% near the rectangular limit.
Combining $\sigma_t = c/BW_{3\text{dB}}$ with Eq.~\eqref{eq:beta_sym_variance} gives the order for a target bandwidth,
\begin{equation}
    p = \frac{1}{2} \left( \frac{1}{4 \sigma_t^2} - 3 \right) = \frac{1}{2} \left( \frac{BW_{3\text{dB}}^2}{4\, c^2} - 3 \right) \, .
    \label{eq:p_from_bw}
\end{equation}
With $c(B)$, this gives $p$ directly from the target bandwidth.
This closed form is differentiable, as a learnable frontend needs.  For the figures in this paper, we instead find $p$ by root finding on the sampled window, so each filter has exactly its design bandwidth.

\paragraph{Carrier and phase.}  As with the gammatone's starting phase $\phi$ in Eq.~\eqref{eq:gammatone_continuous} below, the envelope can modulate a carrier of frequency $f_c$ and any phase: the real filter is $w[n] \cos(\theta[n] + \phi)$ and the complex filter is $w[n]\, e^{j(\theta[n] + \phi)}$, with $\theta[n] = 2\pi (f_c/f_s)(n - N/2)$ zero at the center.  With the DFT-even sampling, the envelope is even about $n = N/2$, so the phases $\phi = \pm\pi/2$ make the real filter odd (antisymmetric) about the center, and its sample sum, its response at DC, is exactly zero for $p > 0$; other phases leave a DC response proportional to $\cos\phi$.  The sine phase, $\phi = -\pi/2$, gives
\begin{equation}
    h[n] = w[n] \sin\left( 2\pi \frac{f_c}{f_s} \left( n - \frac{N}{2} \right) \right) \, .
    \label{eq:gabor_fir}
\end{equation}
The symmetric betatone has linear phase in the generalized sense: because its impulse response is odd rather than even about the center, its phase is linear in frequency plus a constant $\pi/2$ offset, which still gives a constant group delay of $N/(2 f_s) = 12.5$~ms~\citep{oppenheim2010discrete}.  The complex filter is then $w[n]\, e^{j(\theta[n] - \pi/2)}$: its real part is Eq.~\eqref{eq:gabor_fir}, and its imaginary (quadrature) part is $-w[n] \cos \theta[n]$, as plotted in Fig.~\ref{fig:impulse_responses}A.

\subsection{Asymmetric betatones: low-latency gammatone approximations}
\label{sec:asymmetric_gammatone}

Cochlear filtering is asymmetric in time, with fast onsets and slower decays, commonly modeled by the gammatone filter~\citep{patterson1992complex,lyon2017human}:
\begin{equation}
    g(\tau) = \tau^{\gamma - 1} e^{-2\pi b \tau} \cos(2\pi f_c \tau + \phi) , \quad \tau \ge 0 \, ,
    \label{eq:gammatone_continuous}
\end{equation}
where $\gamma$ is the order (typically 4), $b$ sets the bandwidth, $f_c$ is the center frequency, and $\phi$ is the starting phase; $g(\tau)$ is zero for $\tau < 0$, so the impulse response is causal.
In the analog and IIR realizations mentioned in Section~\ref{sec:intro}, gammatones are cascades of $\gamma$ identical resonant stages, so the order is a positive integer.  Yet any real $\gamma \ge 1$ gives a bounded gamma envelope.  Cascades of stages with unequal time constants have impulse responses close to gamma shapes of noninteger order~\citep{papoulis1962fourier}, but standard IIR techniques cannot realize these intermediate orders exactly.  In the beta envelope, $\alpha$ plays the role of the order, with no such restriction in FIR filters, and any $\alpha > 1$ still gives a smooth onset.  We write the order as $\gamma$ rather than the more common $n$: $n$ and $N$ are entrenched in window work as the sample index and the span, and they suggest an integer, whereas $\gamma$ emphasizes a continuous, real shape parameter.  It is also the symbol used by \citet{aertsen1980spectro}, who named the gamma-tone, and by \citet{hohmann2002frequency}.

The gamma envelope peaks at $\tau_{\text{peak}} = (\gamma - 1)/(2\pi b)$, and its 3~dB bandwidth is $BW_{3\text{dB}} = 2b \sqrt{2^{1/\gamma} - 1}$.  Their product, the peak-time--bandwidth product, is a dimensionless constant that depends only on the order, the gamma distribution's shape parameter:
\begin{equation}
    K(\gamma) = \tau_{\text{peak}} \cdot BW_{3\text{dB}} = \frac{\gamma - 1}{\pi} \sqrt{2^{1/\gamma} - 1} , \qquad K(4) \approx 0.415375 \, .
    \label{eq:k_gamma}
\end{equation}

In a fixed 25~ms frame, the exponential tail of a narrow low-frequency gammatone does not die out, and truncating it leaves a step at the end of the frame.  The asymmetric betatone avoids this.  The envelope
\begin{equation}
    w(t) = \left( \frac{t}{t_{\text{peak}}} \right)^{\alpha - 1} \left( \frac{1 - t}{1 - t_{\text{peak}}} \right)^{\beta - 1}
    \label{eq:beta_asym_envelope}
\end{equation}
has unit peak at $t_{\text{peak}}$ of Eq.~\eqref{eq:beta_moments}.  To mimic the gammatone's timing, we set the peak from the channel's bandwidth in bins, $BW_{\text{bins}} = BW_{3\text{dB}} \cdot T$:
\begin{equation}
    t_{\text{peak}} = \frac{K(\gamma)}{BW_{\text{bins}}} \, ,
    \label{eq:dynamic_t_peak}
\end{equation}
the peak time of the gammatone with the same 3~dB bandwidth.  The peak must stay inside the frame, with $t_{\text{peak}} < 1/2$, and this rule guarantees that only for $BW_{\text{bins}} > 2K(\gamma)$.  For $\gamma = 4$, $2K(4)$ is 0.83~bins, below the rectangular-window limit of 0.886~bins, the narrowest 3~dB bandwidth of any beta window with $\alpha, \beta \ge 1$ (Section~\ref{sec:filterbanks}), so $t_{\text{peak}}$ stays below 0.47 for every realizable bandwidth and no cap is needed.  Higher orders would need one: with a 1-bin floor, for $\gamma \ge 5.13$, where $K(\gamma) \ge 1/2$ (integer orders from 6 up), and without a floor, for $\gamma > 4.35$.
\begin{itemize}
    \item \textbf{Wide channels} ($BW_{\text{bins}} \gg 1$): $t_{\text{peak}}$ is much less than 0.5, so the response rises quickly and peaks early, as a gammatone does.
    \item \textbf{Narrow channels} ($BW_{\text{bins}} \to 1$): $t_{\text{peak}}$ rises to 0.42 at the 1-bin floor, so the envelope becomes nearly symmetric and fits within the frame, with zero contact at both ends, instead of overflowing it.
\end{itemize}

\paragraph{Bandwidth design.}  With the mode fixed at $t_{\text{peak}}$ by Eq.~\eqref{eq:dynamic_t_peak}, the bandwidth sets the concentration.  Writing $S = \alpha + \beta$, a beta envelope with mode $t_{\text{peak}}$ has
\begin{equation}
    \alpha = 1 + t_{\text{peak}}\,(S - 2) , \quad \beta = 1 + (1 - t_{\text{peak}})\,(S - 2) \, ,
    \label{eq:alpha_beta_asym}
\end{equation}
leaving one parameter.  This mode-and-concentration parameterization is the same one used for the beta kernels of nonparametric statistics, $\text{Beta}(x/b + 1, (1 - x)/b + 1)$, whose mode is the evaluation point $x$ and whose concentration $S - 2 = 1/b$ is set by the bandwidth $b$; there, the kernels' asymmetry near the ends of $[0, 1]$ avoids boundary bias~\citep{chen1999beta,chen2000beta}.

The spectrum of a general beta envelope is the characteristic function of the beta distribution,
\begin{equation}
    \int_0^1 t^{\alpha - 1} (1 - t)^{\beta - 1} e^{-j 2\pi f t} \, dt = \mathrm{B}(\alpha, \beta)\; {}_1F_1(\alpha; \alpha + \beta; -j 2\pi f) \, ,
    \label{eq:beta_char_fn}
\end{equation}
with $f$ in bins and ${}_1F_1$ the confluent hypergeometric function.  For large $|f|$, ${}_1F_1$ is a sum of two terms decaying as $|f|^{-\alpha}$ and $|f|^{-\beta}$, one from each end of the interval, so the slower one sets the asymptotic decay rate, $-6\min(\alpha, \beta)$~dB/octave.  The betatone's frequency response is this function shifted to the carrier frequency.

For the figures, we find $S$ by root finding so that the sampled envelope has exactly its design bandwidth.  For a closed form, we match the window's variance to a target $\sigma_t^2 = (c/BW_{\text{bins}})^2$.  With $\alpha$ and $\beta$ from Eq.~\eqref{eq:alpha_beta_asym}, the beta variance $\alpha\beta/\bigl((\alpha + \beta)^2(\alpha + \beta + 1)\bigr)$ of Eq.~\eqref{eq:beta_moments} is $\bigl(S - 1 + q(S - 2)^2\bigr)/\bigl(S^2(S + 1)\bigr)$, with $q = t_{\text{peak}}(1 - t_{\text{peak}})$, so matching it gives the cubic
\begin{equation}
    \sigma_t^2 S^3 + (\sigma_t^2 - q)\, S^2 + (4q - 1)\, S + (1 - 4q) = 0 \, ,
    \label{eq:cubic_S}
\end{equation}
whose largest root, the only one above 2 when $\sigma_t^2 < 1/12$ (the rectangular window's variance), gives $\alpha$ and $\beta$ via Eq.~\eqref{eq:alpha_beta_asym}.  In the symmetric case, with $q = 1/4$, it reduces to Eq.~\eqref{eq:p_from_bw} with $S = 2p + 2$.  For asymmetric envelopes, we use a minimax linear fit to the exact product along the gammatone peak rule from 1 to 20 bins, $c(t_{\text{peak}}) \approx 0.276 - 0.047\, t_{\text{peak}}$, which gives $\alpha = 2.50$, $\beta = 5.92$ for the channel of Fig.~\ref{fig:impulse_responses}B, close to the exact-bandwidth design ($2.51$, $5.96$).  With the gammatone peak rule used for the filterbanks, the closed form's 3~dB bandwidth is within 0.4\% of its target from 1 to 20 bins; for arbitrary peak positions down to $t_{\text{peak}} = 0.05$, the error reaches 6\% at the 1-bin floor and 5\% above 2 bins.  The linear fit gives 0.253 at $t_{\text{peak}} = 0.5$; for symmetric envelopes, the $c(B)$ fit of Section~\ref{sec:symmetric_gabor} should be used instead.

\paragraph{The gammatone limit.}  As $t_{\text{peak}} \to 0$ with $\beta$ large, $(1-t)^{\beta-1}$ approaches $e^{-(\beta-1)t}$, and the beta envelope becomes a gamma envelope with shape $\alpha$ in the role of the order $\gamma$.  A gamma envelope of shape $\gamma$ has mode-to-standard-deviation ratio $(\gamma-1)/\sqrt{\gamma}$; matching $t_{\text{peak}} = K(4)/BW_{\text{bins}}$ and $\sigma_t = c/BW_{\text{bins}}$ with $c \to 0.276$ gives the ratio $0.4154/0.276 \approx 1.5 = 3/\sqrt{4}$, so $\alpha$ approaches 4.  The limiting product $0.276$ is the gammatone's own value, $\sqrt{4}\sqrt{2^{1/4}-1}/\pi \approx 0.2769$.  So for wide channels the asymmetric betatone approaches the 4th-order gammatone envelope; in the 30-channel bank below, $\alpha$ reaches 3.86 in the top channel, and harris's noise-bandwidth indicator (Fig.~\ref{fig:bw3db_tradeoff}C) is 5 to 8\% in the low channels and rises to 12.5\% in the top one, close to the gammatone's 12.85\%.  The asymptotic decay is set by the smaller exponent, $-6\min(\alpha,\beta)$~dB/octave, which here is $\alpha$: from $-7.9$~dB/octave in the lowest channel ($\alpha = 1.32$) to $-23$~dB/octave in the highest.

\subsubsection{Zero-at-DC phase alignment}
An asymmetric envelope is not even, so a sine carrier alone does not give zero DC response.  We choose a carrier phase offset $\phi_0$ that makes the DC sum of the real filter zero:
\begin{equation}
    \sum_{n} w[n] \cos(\theta[n] + \phi_0) = 0 \, ,
    \label{eq:zero_dc_sum}
\end{equation}
where $\theta[n] = 2\pi \frac{f_c}{f_s}(n - t_{\text{peak}} N)$ is zero at the envelope peak.  Writing
\begin{equation}
    \sum_{n} w[n] e^{j \theta[n]} = R_0 \, e^{j \psi_0} \, ,
\end{equation}
where $R_0 \ge 0$ and $\psi_0$ are the magnitude and phase of the sum, computed once per filter (the sum is the envelope's DTFT at $-f_c$, with phase measured from the envelope peak), Eq.~\eqref{eq:zero_dc_sum} is satisfied by
\begin{equation}
    \phi_0 = -\psi_0 + \frac{\pi}{2} \pmod{2\pi} \, ,
    \label{eq:phi0_solution}
\end{equation}
(the other root, $-\psi_0 - \pi/2$, gives the same filter with the opposite sign).  This root puts the complex filter's DC response, $R_0 e^{j(\psi_0 + \phi_0)}$, at $jR_0$ in every channel.  Since $\psi_0$ varies smoothly with $f_c$ and the bandwidth, so does the filters' polarity across a filterbank, and the result does not depend on where $\theta$ is referenced: a constant added to $\theta$ is subtracted from $\phi_0$.  Symmetric betatones need no sum: with phase measured from the center, the sine carrier of Eq.~\eqref{eq:gabor_fir} is odd, so its DC sum is zero.  This makes the DC sum of every real filter zero to rounding error (below $10^{-15}$ relative to the peak gain) without a separate high-pass stage.

The complex filter is $w[n]\, e^{j(\theta[n] + \phi_0)}$; Fig.~\ref{fig:impulse_responses}B and C plot its real and imaginary parts.  The phase rotation orients the DC component $R_0$ in the imaginary direction, leaving a zero at DC in the real-part filter.  A frontend that uses the quadrature energy $\sqrt{|H_{\cos}|^2 + |H_{\sin}|^2}$ of the cosine- and sine-phase responses, as LEAF does, sees $|H(0)| = R_0$, the envelope's spectrum at $-f_c$, whatever the phase.  Removing DC from both parts requires a zero, as in the DAPGF below.

\subsection{Betachirps and the beta-windowed APGF/OZGF/DAPGF}\label{sec:betachirp_apgf}
The betatone family extends to chirped and Bessel carriers:
\begin{itemize}
    \item \textbf{Betachirps}: Adding a logarithmic phase term, $\theta_{\text{chirp}}[n] = \theta[n] + c_{\text{ch}} \ln(t / t_{\text{peak}})$ at $t = n/N$, as in the gammachirp~\citep{irino1997gammachirp}, gives an instantaneous frequency $f_{\text{inst}}(\tau) = f_c + c_{\text{ch}}/(2\pi \tau)$ at time $\tau = t T$.  With $c_{\text{ch}} < 0$, it rises with time.  We use $c_{\text{ch}} = -1$, within the wide range of values used for gammachirps.  For channel 6, the instantaneous frequency is 302~Hz at 3.3~ms, 322~Hz at the envelope peak (5.8~ms), and 343~Hz at the end of the frame, always below the nominal $f_c = 349.7$~Hz, which it approaches only as $\tau \to \infty$.  (It is formally negative in the first 0.5~ms, where the envelope is negligible.)  At the envelope peak of a wide channel, which is at $\tau_{\text{peak}} = K(4)/BW_{3\text{dB}}$, the instantaneous frequency is offset from $f_c$ by $c_{\text{ch}}/(2\pi K(4)) \approx 0.38\,c_{\text{ch}}$ times the 3~dB bandwidth.  As with the gammachirp, whose passband peak lies at $f_r + c_{\text{ch}}\, b_1\, \text{ERB}(f_r)/\gamma$ for asymptotic frequency $f_r$, order $\gamma$, and dimensionless bandwidth factor $b_1$~\citep{irino1997gammachirp}, the passband peak of a betachirp is therefore slightly below its nominal carrier frequency: for $c_{\text{ch}} = -1$, by about 0.3 of the 3~dB bandwidth, with the 3~dB bandwidth about 3\% wider than designed, small enough that we do not compensate for them (raising $f_c$ would recenter the passband if needed).  The tap at $t = 0$ is zero because $\alpha$ exceeds 1, so $\ln 0$ is never needed, and the zero-DC phase rotation of Eq.~\eqref{eq:phi0_solution} applies unchanged.
    \item \textbf{Beta-APGF, beta-OZGF, and beta-DAPGF}: The impulse response of an all-pole gammatone filter (APGF)~\citep{lyon1997allpole, katsiamis2007practical} of order $\gamma$ is proportional to $\tau^{\gamma} j_{\gamma-1}(\omega_c \tau) e^{-2\pi b\tau}$, where $j_{\gamma-1}$ is a spherical Bessel function, $\omega_c$ is the imaginary part of the poles (which we set to $2\pi f_c$, though it is not exactly the APGF's peak frequency), and, as for the gammatone, $-2\pi b$ is their real part.  Since $j_{\gamma-1}(x)$ decays as $1/x$, this is a gammatone envelope $\tau^{\gamma-1} e^{-2\pi b\tau}$ times the carrier $\omega_c\tau\, j_{\gamma-1}(\omega_c \tau)$, which has unit amplitude once $\omega_c\tau \gg 1$.  We replace that envelope by a beta envelope, designed as for the asymmetric betatones, and use $w(t)\, \omega_c\tau\, j_{3}(\omega_c \tau)$ for $\gamma = 4$, with $\tau$ in seconds.  A real zero at $s = -z_1$, applied as the two-tap filter $[1, \; -e^{-z_1 / f_s}]$, gives a continuum from the APGF (no zero, $z_1 \to \infty$) through the OZGF ($z_1 = \omega_c/2$) to the DAPGF ($z_1 = 0$, an exact zero at DC)~\citep{katsiamis2007practical}.  Because the two-tap filter adds one sample, these filters use a beta envelope on a span of $N - 1$: it is sampled at $n = 0, \dots, N - 2$, padded with one zero tap, and the two-tap zero is applied as the difference $y[n] = x[n] - e^{-z_1/f_s} x[n-1]$ within those $N$ taps, the first of which is zero; each filter is then normalized to unit peak amplitude in time.  Near the onset the Bessel carrier is not yet a sinusoid: it starts slowly and runs below $f_c$, so the passbands come out somewhat wider than designed and below $f_c$.  For channel 6 (designed for 71.2~Hz), the real filters' 3~dB bandwidths are 75, 74, and 73.5~Hz for the APGF, OZGF, and DAPGF, with passband peaks at 337 to 343~Hz rather than 349.7~Hz.  In the lowest channels, $\omega_c \tau$ stays small over much of the frame ($\omega_c T \approx 5.2$ for channel 0, at 33~Hz), where $\omega_c \tau\, j_3(\omega_c \tau) \approx (\omega_c \tau)^4/105$ suppresses the onset, so the construction suits channels with $\omega_c \tau_{\text{peak}}$ well above $\gamma$.
\end{itemize}

\subsection{Auditory filterbank architecture and bandwidth constraints}\label{sec:filterbanks}
\label{sec:filterbank_architecture}

\subsubsection{The rectangular-window limit and a minimum bandwidth floor}
The rectangular window, $\alpha = \beta = 1$, has a 3~dB bandwidth of
\begin{equation}
    BW_{\text{rect}} \approx 0.885893 \times \frac{f_s}{N} \, ,
    \label{eq:bw_rect_limit}
\end{equation}
35.44~Hz for $N = 400$ at 16~kHz (35.35~Hz for LEAF's 401 taps).  The constant is that of the continuous-time sinc; the sampled rectangle's Dirichlet kernel gives the same value to five digits at these lengths.

Bimodal windows, with more weight near the ends, have a larger variance in time than the rectangle and so can have a narrower 3~dB bandwidth: a U-shaped window $1 + x^2$ reaches 0.80 bins, and two end impulses reach 0.50 bins.  Beta windows with $\alpha$ or $\beta$ below 1, which become infinite at an endpoint, can also be narrower ($\text{Beta}(0.5, 0.5)$ reaches 0.72 bins), but only with high sidelobes ($-8$~dB for $\text{Beta}(0.5, 0.5)$).  We restrict betatones to $\alpha, \beta \ge 1$.

For noise bandwidth (ERB) instead of 3~dB bandwidth, the rectangle is the limit for every window: by the Cauchy--Schwarz inequality, $\text{ENBW}$ is at least 1 for any window, so no FIR filter of $L$ taps (for our DFT-even sampling, the $L = N - 1$ nonzero taps of a span-$N$ window) has a noise bandwidth below $f_s/L$, with equality only for the rectangular window (39.9~Hz for LEAF's 401 taps).

Near these limits, the envelope approaches a boxcar, with $-13.3$~dB sidelobes.  To keep some taper, the betatone filterbank sets a minimum bandwidth,
\begin{equation}
    BW_{\text{min}} = \kappa_{\text{min}} \times \frac{f_s}{N} , \quad \text{with default } \kappa_{\mathrm{min}} = 1~\mathrm{bin} \; (40~\mathrm{Hz}) \, .
    \label{eq:bw_min_param}
\end{equation}
At a bandwidth of 1 bin, the symmetric order is $p = 0.39$ ($\alpha = \beta = 1.39$): the closed form of Eq.~\eqref{eq:p_from_bw} with the $c(B)$ fit gives 0.393, root finding gives 0.392.  The envelope still reaches zero at both ends.

\subsubsection{An illustrative filterbank}\label{sec:illustrative_fb}
To illustrate betatone filterbanks, we construct one with $M = 30$ channels at a sample rate of $f_s = 16$~kHz and a span of $N = 400$ samples (25~ms), so that 1 bin, $f_s/N$, is 40~Hz, and we arrange to have the bandwidth of the lowest channel exactly at that 1-bin floor.  The center frequencies $f_0, \dots, f_{M-1}$ are equally spaced in $\ln(1 + f/f_{\text{break}})$, roughly linear below $f_{\text{break}}$ and logarithmic above.  This is a generalized mel scale~\citep{lyon2017human}; it is the standard mel scale for $f_{\text{break}} = 700$~Hz and Moore's ERB-number scale for $f_{\text{break}} \approx 228.8$~Hz (Section~\ref{sec:leaf}).  Each channel's design bandwidth is the local spacing of the centers, $BW_k = (f_{k+1} - f_{k-1})/2$, with one-sided differences at the ends, so adjacent channels cross near their half-power points.  We fixed $f_{M-1}$ at 7.2~kHz and $f_0$ at $f_{\text{break}}/10$, and solved for $f_{\text{break}}$ so that the bandwidth of channel 0, $f_1 - f_0$, is exactly 1 bin; that gives $f_{\text{break}} = 330$~Hz and $f_0 = 33.0$~Hz.

\subsubsection{Filterbank comparison: Gabor vs.\ gammatone approximations}
\begin{figure}[tbp]
\centering
\includegraphics[width=\linewidth]{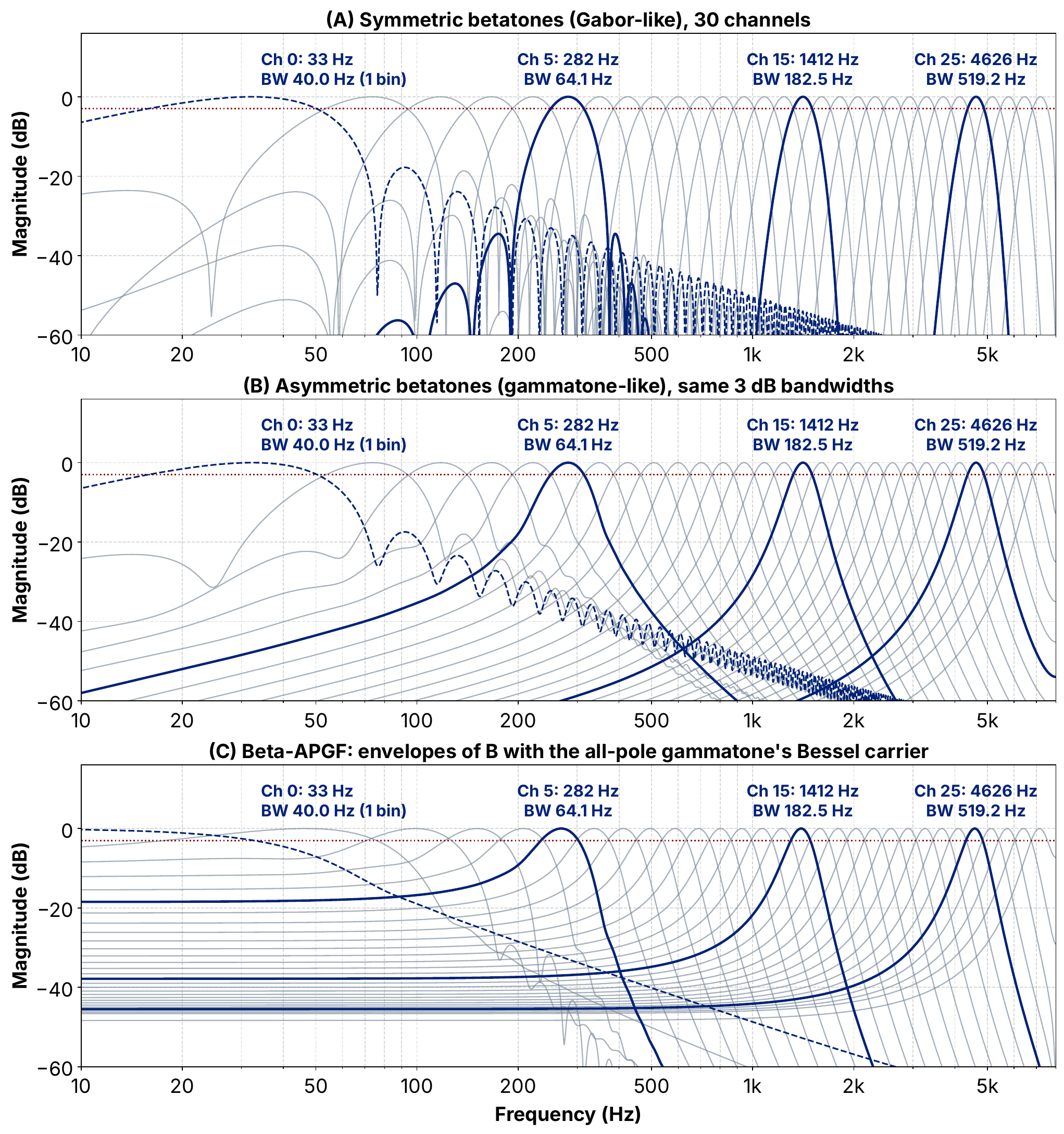}
\caption{{\bf Frequency responses of 30-channel betatone filterbanks (span $N = 400$, $f_s = 16$~kHz, bandwidth floor 1 bin = 40~Hz).}  Each response is normalized to its peak; channels 5, 15, and 25 are highlighted and labeled with their center frequencies and 3~dB bandwidths, and channel 0 is dashed.  The dotted line is $-3$~dB.
(A) Symmetric betatones (Gabor approximation).  Channel 0, centered at 33.0~Hz, is at the 1-bin floor ($p = 0.39$), above the 0.886-bin rectangular limit.
(B) Asymmetric betatones (gammatone approximation) with $t_{\text{peak}}$ from Eq.~\eqref{eq:dynamic_t_peak}: high channels peak early for low latency, and low channels become nearly symmetric to avoid tail truncation.  In A and B, every real filter has zero response at DC.  (C) Beta-APGF filterbank: the envelopes of B with the all-pole gammatone's Bessel carrier, whose skirts are steep on the high side and level off on the low side; it does not reject DC.}
\label{fig:filterbanks_gabor_vs_gammatone}
\end{figure}

Fig.~\ref{fig:filterbanks_gabor_vs_gammatone} shows the frequency responses of the illustrative filterbank; the real filters of panels A and B use the sine carrier of Eq.~\eqref{eq:gabor_fir} and the phase $\phi_0$ of Eq.~\eqref{eq:phi0_solution}, so each has an exact zero at DC:
\begin{itemize}
    \item \textbf{Panel (A): Symmetric betatones (Gabor approximation)}: constant group delay and symmetric main lobes.  Adjacent channels cross near their half-power points (between $-3.0$ and $-3.6$~dB).
    \item \textbf{Panel (B): Asymmetric betatones (gammatone approximation)}: the same center frequencies and 3~dB bandwidths, with fast onsets and low latency.  Their magnitude responses are no more asymmetric than those of panel A: the spectrum of a real envelope has even magnitude, so a complex betatone's response is symmetric about $f_c$ in linear frequency, and a real one departs from that only through its negative-frequency image.  The apparent asymmetry comes from the logarithmic frequency axis; the asymmetric envelope changes the timing and phase, not the skirt symmetry.
    \item \textbf{Panel (C): Beta-APGF (Section~\ref{sec:betachirp_apgf})}: the same envelopes, with the all-pole gammatone's Bessel carrier.  Here the skirts are genuinely asymmetric, steep on the high side and leveling off on the low side (at about $-16$~dB for channel 5 and $-37$~dB for channel 15), like the masking-derived shapes of auditory filters.  Such asymmetry takes a pole structure or a chirp, as in the APGF and the gammachirp~\citep{irino1997gammachirp}; an envelope alone cannot produce it.
\end{itemize}

\subsubsection{Bandwidth matching: 3~dB bandwidth vs.\ equivalent rectangular bandwidth}\label{sec:bw_matching}
When comparing or co-designing Gabor and gammatone filterbanks, one can match filters by 3~dB bandwidth or by equivalent rectangular bandwidth (ERB, the noise bandwidth):
\begin{equation}
    \text{ERB} = \frac{\int_0^\infty |H(f)|^2 \, df}{\max |H(f)|^2} = \frac{\int_0^1 |w(t)|^2 \, dt}{\left( \int_0^1 w(t) \, dt \right)^2} \, .
    \label{eq:erb_def}
\end{equation}
These two expressions for ERB agree for narrowband filters, whose negative-frequency image contributes negligibly at positive frequencies (by Parseval's theorem applied to the baseband envelope $w$), with ERB in bins when $t$ is normalized time.  The second form also assumes a plain sinusoidal carrier, so that the response peaks at $f_c$ with the envelope's DC gain; it therefore applies to the betatones, but not to the betachirps or the Bessel-carrier filters of Section~\ref{sec:betachirp_apgf}; and the lowest channels, which interact with their negative-frequency images, depart from it.  For a beta envelope, the time-domain form has a closed form in terms of the beta function,
\begin{equation}
    \text{ERB}_{\text{bins}}(\alpha, \beta) = \frac{\mathrm{B}(2\alpha - 1, 2\beta - 1)}{\mathrm{B}(\alpha, \beta)^2} \, ,
    \label{eq:beta_erb}
\end{equation}
which matches the sampled noise bandwidth of Eq.~\eqref{eq:enbw} to within 0.15\% for the envelopes used here (the largest differences are for exponents near 1).  It is exact and differentiable, so a design or training procedure can target noise bandwidth directly, rather than through the 3~dB fits $c(B)$ and $c(t_{\text{peak}})$, which are calibrated for 3~dB bandwidth.
For a fourth-order gammatone, the ERB exceeds the 3~dB bandwidth by about 12\%:
\begin{equation}
    \frac{\text{ERB}_{\text{gt}}}{BW_{3\text{dB},\,\text{gt}}} = \frac{\frac{5\pi}{16} b}{2b \sqrt{2^{1/4} - 1}} = \frac{5\pi}{32 \sqrt{2^{1/4} - 1}} \approx 1.12850 \, ,
    \label{eq:ratio_gt_erb}
\end{equation}
while for a Gabor filter, only about 6\%:
\begin{equation}
    \frac{\text{ERB}_{\text{gb}}}{BW_{3\text{dB},\,\text{gb}}} = \frac{\frac{1}{2\sqrt{\pi} \sigma_t}}{\frac{\sqrt{\ln 2}}{\pi \sigma_t}} = \frac{\sqrt{\pi}}{2\sqrt{\ln 2}} \approx 1.06447 \, .
    \label{eq:ratio_gb_erb}
\end{equation}
The gammatone's power skirts decay only as $1/f^8$ ($-24$~dB/octave in amplitude), so they collect more noise power than the Gaussian's.  Matching the Gabor to the gammatone by ERB therefore widens the Gabor's 3~dB bandwidth by
\begin{equation}
    \frac{BW_{3\text{dB},\,\text{gb}}}{BW_{3\text{dB},\,\text{gt}}} = \frac{1.12850}{1.06447} = \frac{5\sqrt{\pi \ln 2}}{16\sqrt{2^{1/4} - 1}} \approx 1.06015 \, ,
    \label{eq:gabor_erb_widening}
\end{equation}
about 6.0\% (and narrows it in time by a similar percentage).  
We use 3~dB bandwidth matching in this section's illustrations, and noise-bandwidth matching for the ERB-scale filterbanks of Section~\ref{sec:leaf}.

\subsection{Design recipe for a betatone filter}\label{sec:recipe}

The steps to design one betatone filter, given a center frequency $f_c$ and a target bandwidth, collect the results of Sections~\ref{sec:symmetric_gabor}, \ref{sec:asymmetric_gammatone}, and~\ref{sec:filterbanks}.  After step 2, choose between steps 3 and 4, depending on which kind of filter you want.  A filterbank shares $f_s$ and $N$ and repeats from step 2 for each channel.
\begin{enumerate}
    \item \textbf{Sample rate and span.}  If they are not given, choose $f_s$ comfortably above twice the highest frequency of interest, and choose $N$ at least $f_s$ divided by the narrowest 3~dB bandwidth needed, so that every target bandwidth is at least 1~bin.
    \item \textbf{Target in bins.}  Express the target in bins of $f_s/N$, as $B = BW_{3\text{dB}} N/f_s$, or as $B_{\text{ERB}} = \text{ERB}\, N/f_s$ for a noise-bandwidth target.  Check it against the limits: $B$ must be at least 0.886~bins (Eq.~\eqref{eq:bw_rect_limit}), and $B_{\text{ERB}}$ at least $N/(N - 1)$, the $f_s/L$ limit for the $L = N - 1$ nonzero taps; no filter of this span can meet a target below these.  A filterbank may also set a floor $\kappa_{\text{min}}$ on $B$ (1~bin by default, as in step 1; Eq.~\eqref{eq:bw_min_param}), and design any channel that would fall below it at the floor instead.
    \item \textbf{Symmetric (Gabor-like) betatone.}
    \begin{enumerate}
        \item Order: Set $p = \frac{1}{2} \bigl( B^2/(4c^2) - 3 \bigr)$ with $c = \sqrt{\ln 2}/\pi - 0.0130/(B^2 + 0.613)$ (Eq.~\eqref{eq:p_from_bw}).  Or exactly, root-find $p$ on the sampled window's 3~dB bandwidth, or on its noise bandwidth (Eq.~\eqref{eq:beta_erb}, with $\alpha = \beta = p + 1$).
        
        \item Envelope: The power-of-Welch envelope samples are $w[n] = [4t(1 - t)]^p$ at $t = n/N$, for $n = 0, \dots, N - 1$.  For $p > 0$, the first sample is zero; the maximum is 1, at tap $n = \tfrac{N}{2}$.
        
        \item Carrier: The real filter with an exact zero at DC is $h[n] = w[n] \sin\bigl( 2\pi (f_c/f_s)(n - N/2) \bigr)$ (Eq.~\eqref{eq:gabor_fir}). The complex filter is $w[n]\, e^{j(2\pi (f_c/f_s)(n - N/2) + \phi)}$, for any constant phase offset $\phi$.
    \end{enumerate}
    \item \textbf{Asymmetric (gammatone-like) betatone.}
    \begin{enumerate}
        \item Peak: From your preferred gammatone order $\gamma$, find the peak-time--bandwidth product $K(\gamma) = \frac{\gamma - 1}{\pi} \sqrt{2^{1/\gamma} - 1}$ (Eq.~\eqref{eq:k_gamma}), which is $K(4) = 0.415375$ for the typical fourth-order gammatone.  Then set $t_{\text{peak}} = K(\gamma)/B$, where $B$ is the 3~dB bandwidth in bins (Eq.~\eqref{eq:dynamic_t_peak}).
        
        \item Shape: With $\sigma_t^2 = \bigl( (0.276 - 0.047\, t_{\text{peak}})/B \bigr)^2$ and $q = t_{\text{peak}}(1 - t_{\text{peak}})$, take $S$ as the largest root (the only one above 2) of $\sigma_t^2 S^3 + (\sigma_t^2 - q)\, S^2 + (4q - 1)\, S + (1 - 4q) = 0$ (Eq.~\eqref{eq:cubic_S}), for example by the trigonometric form of Cardano's formula, and set $\alpha = 1 + t_{\text{peak}}(S - 2)$ and $\beta = 1 + (1 - t_{\text{peak}})(S - 2)$.  Or exactly: root-find $S$ on the sampled window's bandwidth; for a noise-bandwidth target, also iterate $t_{\text{peak}}$ with the realized 3~dB bandwidth.
        
        \item Envelope: The peak-normalized beta-distribution envelope samples, at $t = n/N$ for $n = 0, \dots, N - 1$, are
        \[
            w[n] = \left( \frac{t}{t_{\text{peak}}} \right)^{\alpha - 1} \left( \frac{1 - t}{1 - t_{\text{peak}}} \right)^{\beta - 1} \, .
        \]  The first sample is zero and the maximum value is close to 1 where $n$ is close to $t_{\text{peak}} N$.
        
        \item Carrier: Let $\theta[n] = 2\pi (f_c/f_s)\, n$ for $n = 0, \dots, N - 1$.  The complex filter is $w[n]\, e^{j(\theta[n] + \phi)}$, for any constant phase offset $\phi$, which does not affect its magnitude response.  For a real filter with an exact zero at DC, compute the complex DC response with $\phi = 0$, $R_0 e^{j\psi_0} = \sum_n w[n]\, e^{j\theta[n]}$, and set $\phi_0 = -\psi_0 + \pi/2$, which rotates that response onto the imaginary axis (Eq.~\eqref{eq:phi0_solution}); the real filter is the real part of the complex filter with $\phi = \phi_0$, $h[n] = w[n] \cos(\theta[n] + \phi_0)$.
        
    \end{enumerate}
\end{enumerate}

\section{Comparison with learnable frontends: LEAF and the bandwidth wall}\label{sec:leaf}
\label{sec:leaf_comparison}

To see the effect of truncation in a machine-hearing setting, we compare betatones with the Gabor filters of LEAF~\citep{zeghidour2021leaf}, a learnable audio frontend that uses 40 complex Gabor kernels of 401 taps at $f_s = 16$~kHz, $e^{-m^2/2\sigma^2} e^{j\omega_c m}$ for $m = -200, \dots, 200$ samples, followed by a squared-modulus (quadrature energy) nonlinearity.

LEAF initializes its Gabor filters at the center frequencies of a 40-channel mel filterbank spanning 60 to 7800~Hz, with $\sigma$ set for an intended 3~dB bandwidth about 1.06 times the channel spacing.  LEAF computes these on the frequency grid of a 512-point DFT, which quantizes the lowest channels coarsely (its channels 1 to 5 all come out with the same $\sigma$, up to 24\% too wide); we use the unquantized values instead: the exact mel center frequencies (106.1, 155.0, 206.9~Hz, \dots), and $\sigma = \sqrt{\ln 2}/(\pi BW_{3\text{dB}})$ with the intended 3~dB bandwidths (50.4, 53.4, 56.7~Hz, \dots).

Training changes the centers and bandwidths of such frontends relatively little from their initial values~\citep{schluter2022efficientleaf,anderson2023learnable}, so the initial filters matter.  We have not trained LEAF or any other model with betatone filters: the comparisons below are of the filters themselves, as initializations, and whether their differences change performance on a downstream task remains to be tested.  The same observation motivates initializing on a better auditory scale, such as Moore's ERB scale ($f_{\mathrm{break}} \approx 228.8$~Hz) rather than the conventional mel scale ($700$~Hz), and that in turn pushes the lowest channels toward the rectangular-window limit.

\subsection{Standard mel scale (\texorpdfstring{$f_{\mathrm{break}} = 700$}{f\_break = 700}~Hz)}
\begin{figure}[tbp]
\centering
\includegraphics[width=0.97\linewidth]{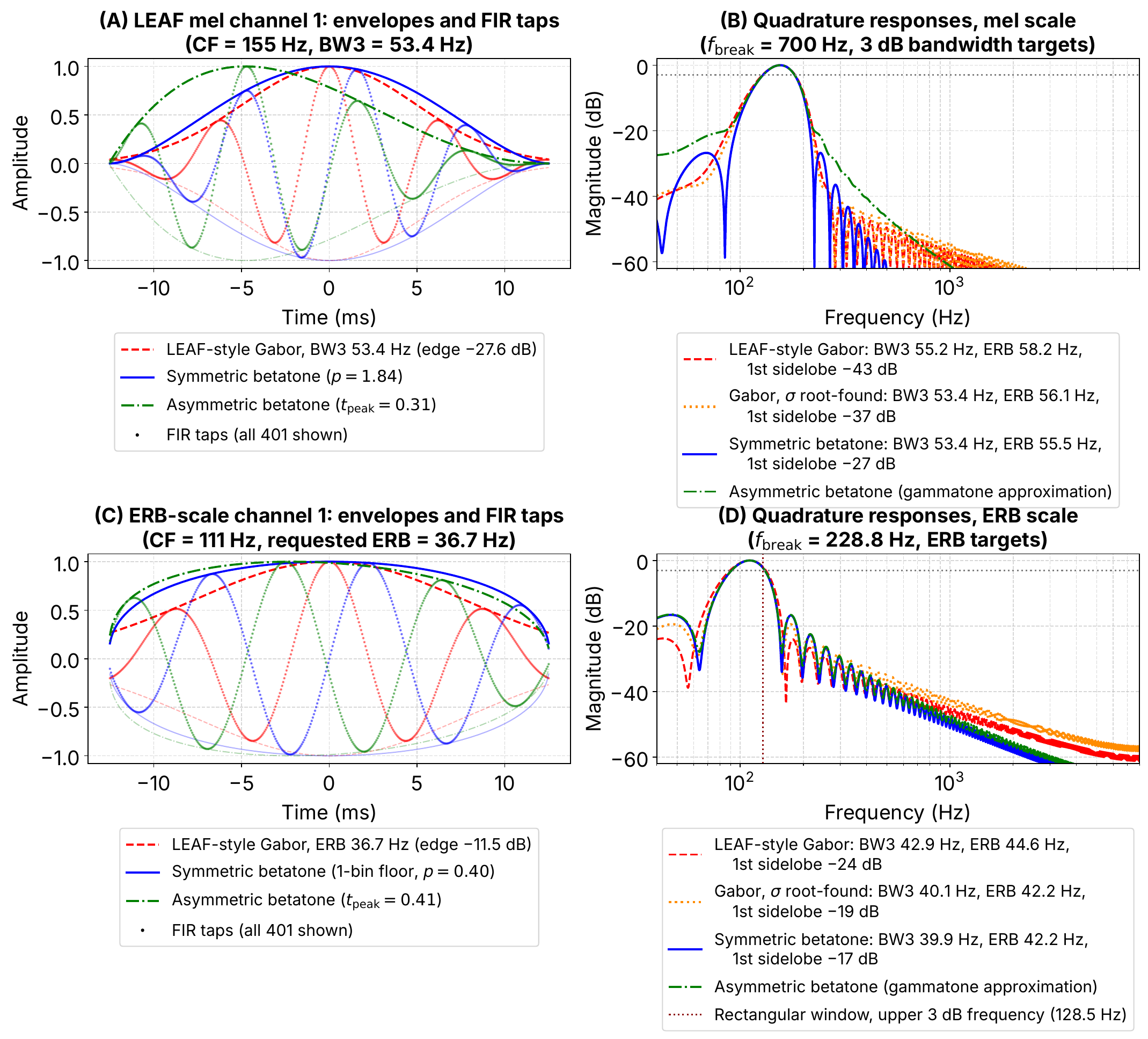}
\caption{{\bf Betatones vs.\ LEAF-style truncated Gabor filters (401 taps at 16~kHz; betatones on span 402).}  Dots mark the 401 taps (cosine or sine phase).
(A) LEAF's mel channel 1 (of 0 to 39, with $f_c = 155.0$~Hz, intended 3~dB bandwidth 53.4~Hz, unquantized).  The Gaussian is cut at 0.042 ($-27.6$~dB) at the frame ends; the symmetric ($p = 1.84$) and asymmetric ($t_{\text{peak}} = 0.31$) betatones reach zero.
(B) Quadrature responses, $\sqrt{|H_{\cos}|^2 + |H_{\sin}|^2}$, including a Gaussian with $\sigma$ root-found such that the truncated kernel has the betatone's bandwidth (dotted).  The truncated Gaussians have lower near-in sidelobes but a $-6$~dB/octave far-out plateau; the symmetric betatone falls at about $-17$~dB/octave.
(C) ERB-scale channel 1 (of 0 to 39, with $f_c = 110.9$~Hz), whose requested noise bandwidth, the ERB of 36.7~Hz, is below 39.9~Hz, the smallest noise bandwidth of any 401-tap filter.  The LEAF-style Gaussian, with $\sigma$ set for the requested noise bandwidth, is cut at only 0.27 ($-11.5$~dB); the betatones sit at the 1-bin floor on their 3~dB bandwidth ($p = 0.40$).
(D) The LEAF-style Gaussian realizes a noise bandwidth of 44.6~Hz; the betatone and the root-found Gaussian (dotted) realize 42.2~Hz.  The betatone has higher first sidelobes ($-17$~dB, vs.\ $-24$ and $-19.5$~dB) and lower far-out leakage (by 3 to 7 and 6 to 10~dB).  The dotted line marks the rectangular window's upper 3~dB frequency.  The quadrature responses in (B) and (D) do not fall toward DC; see the text.}
\label{fig:leaf_comparison}
\end{figure}

At LEAF's channel 1, its second ($f_c = 155.0$~Hz, intended $BW = 53.4$~Hz = 1.34 bins), the Gaussian has $\sigma = 4.96$~ms (79.4 samples).  The kernel ends at $\pm 12.5$~ms, or $\pm 2.52\sigma$, where the envelope is 0.042 ($-27.6$~dB) (Fig.~\ref{fig:leaf_comparison}A).  For comparison, we design a symmetric betatone and an asymmetric betatone to the same 3~dB bandwidth ($p = 1.84$; $t_{\text{peak}} = 0.31$, $\alpha = 2.01$, $\beta = 3.25$).  LEAF's formula sets $\sigma$ for the untruncated Gaussian, so the truncated kernel comes out slightly wider, 55.2~Hz.  As an equal-bandwidth baseline, we also root-find $\sigma$ so that the truncated kernel itself has a 3~dB bandwidth of 53.4~Hz ($\sigma = 5.18$~ms, 82.9 samples, cut at 0.054, or $-25.3$~dB).

Fig.~\ref{fig:leaf_comparison}B shows their quadrature responses $\sqrt{|H_{\cos}(f)|^2 + |H_{\sin}(f)|^2}$, matching LEAF's squared-modulus output.  As noted for asymmetric betatones, the quadrature energy keeps the envelope's response at $-f_c$, so these curves do not fall toward DC as the real filters of Fig.~\ref{fig:filterbanks_gabor_vs_gammatone} do; a frontend that needs DC rejection in both parts can add the DAPGF's two-tap zero.
\begin{itemize}
    \item \textbf{Near the main lobe}: the LEAF-style Gaussian has no near-in sidelobes above $-43$~dB, and the equal-bandwidth Gaussian none above $-37$~dB, while the symmetric betatone's first sidelobes are at $-27$~dB, at 241~Hz (above the passband) and near 70~Hz (below it).
    \item \textbf{Far out}: above about 300~Hz, the boundary step dominates the Gaussian's response: a sidelobe plateau starting near $-43$~dB that decays at only $-6$~dB/octave.  The symmetric betatone ($\alpha = 2.84$, about $-17$~dB/octave) falls well below it: the maximum response in each octave between 1 and 8~kHz is 26 to 51~dB lower than the LEAF-style Gaussian's, and 28 to 53~dB lower than the equal-bandwidth Gaussian's, whose larger $\sigma$ leaves a larger step at the frame ends.  The asymmetric betatone, whose onset exponent is only $\alpha = 2.0$ at this bandwidth, does better than the two Gaussians by 5 to 17~dB and 6.5 to 18.5~dB.  Against a 4th-order gammatone truncated to the same 401 taps, with $b$ set for the same 3~dB bandwidth (cut at 0.068, or $-23.4$~dB), the asymmetric betatone is 3.6 to 15.5~dB lower between 1 and 8~kHz, though 3.2~dB higher between 0.5 and 1~kHz.
\end{itemize}

\subsection{Moore's ERB scale (\texorpdfstring{$f_{\mathrm{break}} = 228.8$}{f\_break = 228.8}~Hz): the bandwidth wall}
The equivalent rectangular bandwidth of human auditory filters follows \citet{glasberg1990derivation}:
\begin{equation}
    \text{ERB}(f) = 24.7 \left( \frac{f}{228.833} + 1 \right) \, ,
\end{equation}
with a low-frequency limit of 24.7~Hz.  The ERB-number (Cam) scale, the integral of $1/\text{ERB}(f)$, is $(228.8/24.7)\ln(1 + f/228.8)$, so it is the generalized mel scale with $f_{\mathrm{break}} \approx 228.8$~Hz~\citep{lyon2017human}.  The range from 60 to 7800~Hz spans 30.8 Cams; at a spacing of 1~ERB it would hold about 32 channels, and even 0 to 8~kHz holds only about 34.

Since the ERB scale is defined by noise bandwidths, the natural initialization on it matches each filter's noise bandwidth, Eq.~\eqref{eq:erb_def}, to $\text{ERB}(f)$ at its center frequency.  We keep LEAF's 40 channels and its layout, now on the ERB-number scale: 42 edges uniform in Cams from 60 to 7800~Hz, with the channel centers at the 40 interior edges (84.4, 110.9, 139.6, 170.7~Hz, \dots).  The channels are then spaced 0.75~ERB apart and overlap more than in the mel case: Gabor filters with noise bandwidth $\text{ERB}(f)$ have 3~dB bandwidth $\text{ERB}(f)/1.0645$, and adjacent ones cross at about $-1.9$~dB.

At low frequencies this asks the impossible of 25~ms filters.  As noted above, no 401-tap FIR filter has a noise bandwidth below $f_s/401 = 39.9$~Hz, and $\text{ERB}(f)$ is below that for $f < 140.8$~Hz.  So the lowest three channels (84, 111, and 140~Hz, requesting 33.8, 36.7, and 39.8~Hz) cannot be realized by any filter of that length, and the next ones are close to the limit.

LEAF's design process does not recognize bandwidth targets below the limit; truncation simply delivers a wider bandwidth.  At channel 1 (110.9~Hz), the LEAF-style Gaussian with the requested noise bandwidth of 36.7~Hz has $\sigma = 7.69$~ms (123.1 samples) and is cut at $\pm 1.62\sigma$, where the envelope is 0.27 ($-11.5$~dB) (Fig.~\ref{fig:leaf_comparison}C); its actual noise bandwidth is 44.6~Hz, 22\% wider than requested.  The truncated Gaussians come out 29, 22, and 16\% too wide for channels 0 to 2, and still 11 to 2\% too wide for channels 3 to 7, where the requests are feasible.
That excess in the feasible channels comes from LEAF's formula, which sets $\sigma$ for the untruncated Gaussian; root-finding $\sigma$ on the truncated kernel meets those requests.  More generally, below about 1.5~bins the LEAF-style Gaussian's realized noise bandwidth departs increasingly from the request (16\% too wide at 1~bin), approaching the rectangular window's 39.9~Hz only as the request goes to zero.

A betatone can be designed for any noise bandwidth above the rectangular window's 39.9~Hz and delivers it exactly.  With the 1-bin floor on its 3~dB bandwidth ($p = 0.40$), its noise bandwidth is 42.2~Hz, so channels 0 to 2 are designed at the floor; each is still narrower than the corresponding LEAF-style Gaussian (43.5 to 46.1~Hz), and its envelope reaches zero at both ends (Fig.~\ref{fig:leaf_comparison}C).  From channel 3 (171~Hz) up, the betatones meet the requested ERB exactly.
At the floor, the comparison is not one-sided (Fig.~\ref{fig:leaf_comparison}D).  Against a truncated Gaussian root-found to the betatone's noise bandwidth, 42.2~Hz (cut at 0.42, or $-7.5$~dB, and also close to a boxcar), the betatone's first sidelobe is 2.7~dB higher, and its far-out response is 6 to 10~dB lower between 1 and 8~kHz; the far-out advantage is modest because $\min(\alpha, \beta)$ is only 1.40, which gives about $-8.4$~dB/octave.

\begin{figure}[tbp]
\centering
\includegraphics[width=\linewidth]{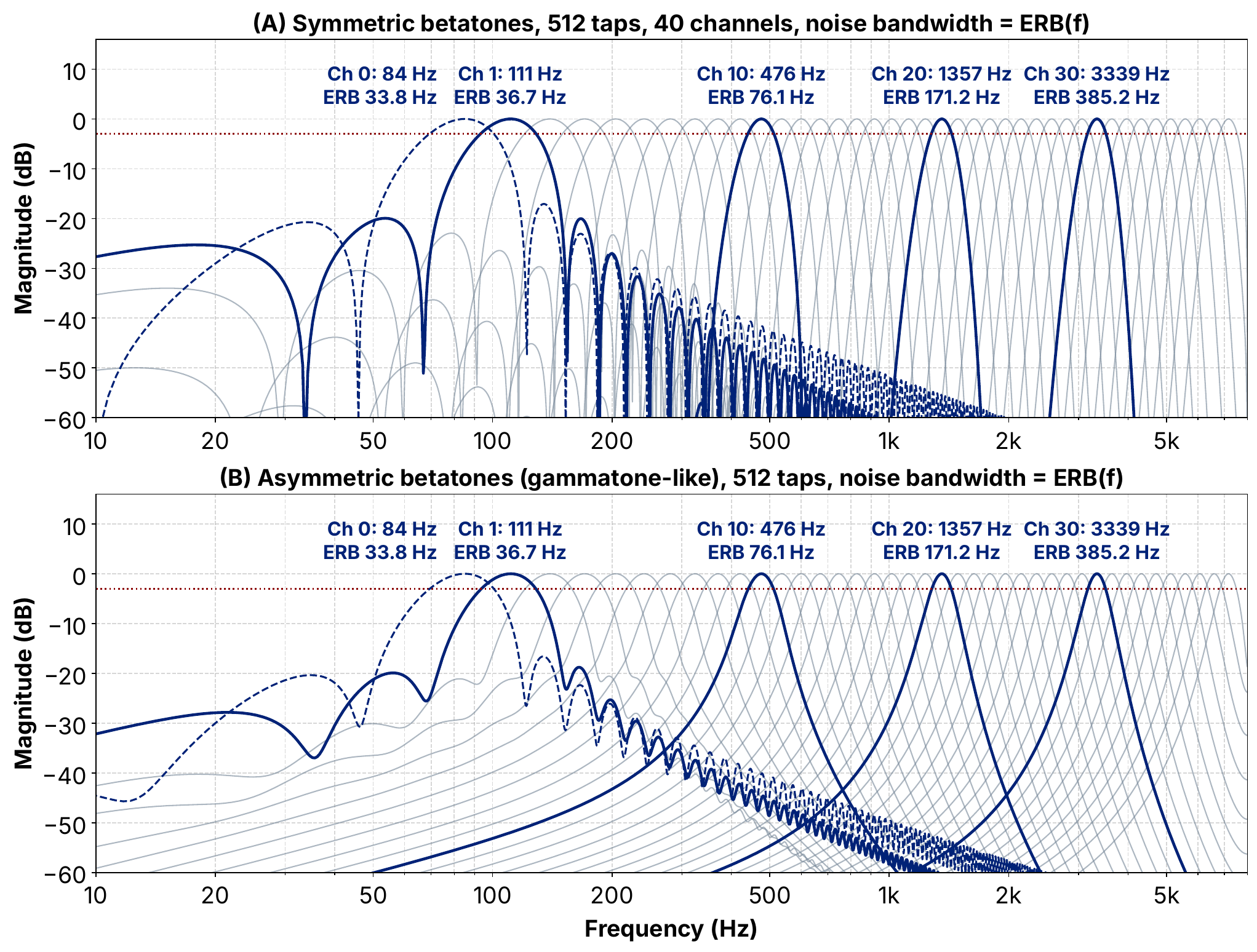}
\caption{{\bf ERB-scale auditory filterbanks with 512-tap betatones (32~ms at $f_s = 16$~kHz).}  Forty channels in LEAF's layout on the ERB-number scale (edges from 60 to 7800~Hz), each designed so its noise bandwidth equals the Glasberg--Moore $\text{ERB}(f)$ at its center frequency; with this kernel length no channel needs the bandwidth floor.  (A) Symmetric betatones.  (B) Asymmetric betatones (gammatone approximation, $t_{\text{peak}} = K(4)/BW_{\text{bins}}$, with $BW_{\text{bins}}$ the realized 3~dB bandwidth, found by iterating the design).  Channels 1, 10, 20, and 30 are highlighted and labeled with their center frequencies and ERBs; the lowest channel, 0, is dashed.  The dotted line is $-3$~dB.}
\label{fig:erb_filterbank_512}
\end{figure}

\paragraph{Longer kernels.}  The bandwidth wall moves with the kernel length.  The lowest channel's request, 33.8~Hz, is above $f_s/L$ for $L \ge 474$ taps (29.6~ms), though at that length only a boxcar reaches it; a betatone at the 1-bin floor reaches it with a span of about 500 taps.  With 512-tap kernels (a DFT-even span of 512, 32~ms, 1 bin = 31.25~Hz), every channel of the 40-channel ERB-scale bank can be designed with its noise bandwidth exactly equal to $\text{ERB}(f)$, with none at the floor: the lowest channel has $p = 0.50$ (3~dB bandwidth 32.2~Hz), and adjacent channels cross between $-1.7$ and $-1.9$~dB (Fig.~\ref{fig:erb_filterbank_512}).  The asymmetric bank is equally exact, with crossovers between $-1.8$ and $-2.3$~dB.  At this length, the 1-bin floor's noise bandwidth, 33.0~Hz, equals $\text{ERB}(f)$ at 77~Hz, so a betatone realizes the ERB exactly for any center frequency from 77~Hz up (from 61~Hz up without the floor, where $\text{ERB}(f) = f_s/L$ with $L = 511$); the bank's lowest channel is at 84.4~Hz.  A LEAF-style truncated Gaussian of the same length would still come out 11\% too wide in the lowest channel, cut at 0.16 ($-16$~dB); with $\sigma$ root-found, it would meet the request, cut at 0.34 ($-9.3$~dB).

The betatone framework therefore handles the bandwidth wall explicitly rather than implicitly:
\begin{enumerate}
    \item The parameter $\kappa_{\mathrm{min}}$ (default 1 bin: 40~Hz in 3~dB bandwidth for the 400-span bank, 39.9~Hz for 401-tap kernels, about 42~Hz in noise bandwidth) sets the narrowest filter the bank will use, above the limits, and every channel delivers either its design bandwidth or the floor.
    \item At the floor, the symmetric order is $p = 0.39$ to 0.40 ($\alpha = \beta \approx 1.4$), and the envelope still reaches zero at both ends.
    \item In a learnable frontend, enforcing $p \ge p_{\text{min}} > 0$ (or a bandwidth floor) during initialization and training keeps filters away from boxcar degeneration.  A smooth parameterization such as $p = p_{\text{min}} + \text{softplus}(\tilde p)$ keeps gradients nonzero near the floor, where a hard clamp would zero them.  For trainable asymmetric betatones, the root of Eq.~\eqref{eq:cubic_S} can be differentiated implicitly, through $dS/dB = -\left( \partial_{\sigma_t^2} P \; d\sigma_t^2/dB + \partial_q P \; dq/dB \right) / \partial_S P$, with $P(S; \sigma_t^2, q)$ the cubic and $B$ the target bandwidth; both terms appear because the peak rule ties $t_{\text{peak}}$, and so $q$, to the bandwidth; the peak rule is smooth in the bandwidth, so this derivative is defined everywhere.  Alternatively, $\alpha$ and $\beta$ can be trained directly.  To target noise bandwidth, Eq.~\eqref{eq:beta_erb} can replace the 3~dB model.
\end{enumerate}

\section{Relation to prior methods}
\label{sec:prior}

This section compares betatones with three other approaches to finite support: tapering a Gabor or gammatone with a secondary window, sizing each kernel to its bandwidth, and the asymmetric windows designed for low-delay speech analysis.  It ends with a note on the direction of time, which matters when windows are read as filters or used as convolutional kernels.

\paragraph{Secondary windows.}  A truncated Gabor or gammatone multiplied by a secondary taper also avoids the boundary step, but the taper sets a minimum bandwidth of its own: 1.44 bins for Hann (57.3~Hz for 401 taps) and 1.19 bins for a sine taper (47.3~Hz).  A Hann-tapered Gabor therefore cannot be designed for the 53.4~Hz mel channel of Fig.~\ref{fig:leaf_comparison}, and neither taper reaches the 1-bin floor.  Where the tapered design is feasible, it keeps the Gaussian's low near-in sidelobes, but the betatone's far-out response is lower.  Designed for a 70~Hz bandwidth at the 155~Hz channel of Fig.~\ref{fig:leaf_comparison}A, a Hann-tapered Gabor has its first sidelobe at $-62$~dB, vs.\ $-39$~dB for the betatone, but a response 20 to 47~dB higher between 1 and 8~kHz; at that channel's own 53.4~Hz, a sine-tapered Gabor has its first sidelobe at $-33$~dB, vs.\ $-27$~dB, and a response 10 to 24~dB higher.

\paragraph{Variable-length kernels.}  EfficientLEAF~\citep{schluter2022efficientleaf} sizes each Gabor kernel in proportion to its inverse bandwidth, grouping filters to keep the computation efficient; this reduces truncation at low frequencies and wasted computation at high frequencies.  Our betatone filterbank examples keep a single kernel length for all channels, which keeps convolutions uniform and latency bounded, and handle the narrowest channels with the explicit floor; the two approaches could be combined, with beta envelopes on per-group spans.  Even just two groups could greatly reduce the total computation for an auditory filterbank if the rolloff steepness goals on the high-frequency channels are not too strict.

\begin{figure}[tbp]
\centering
\includegraphics[width=\linewidth]{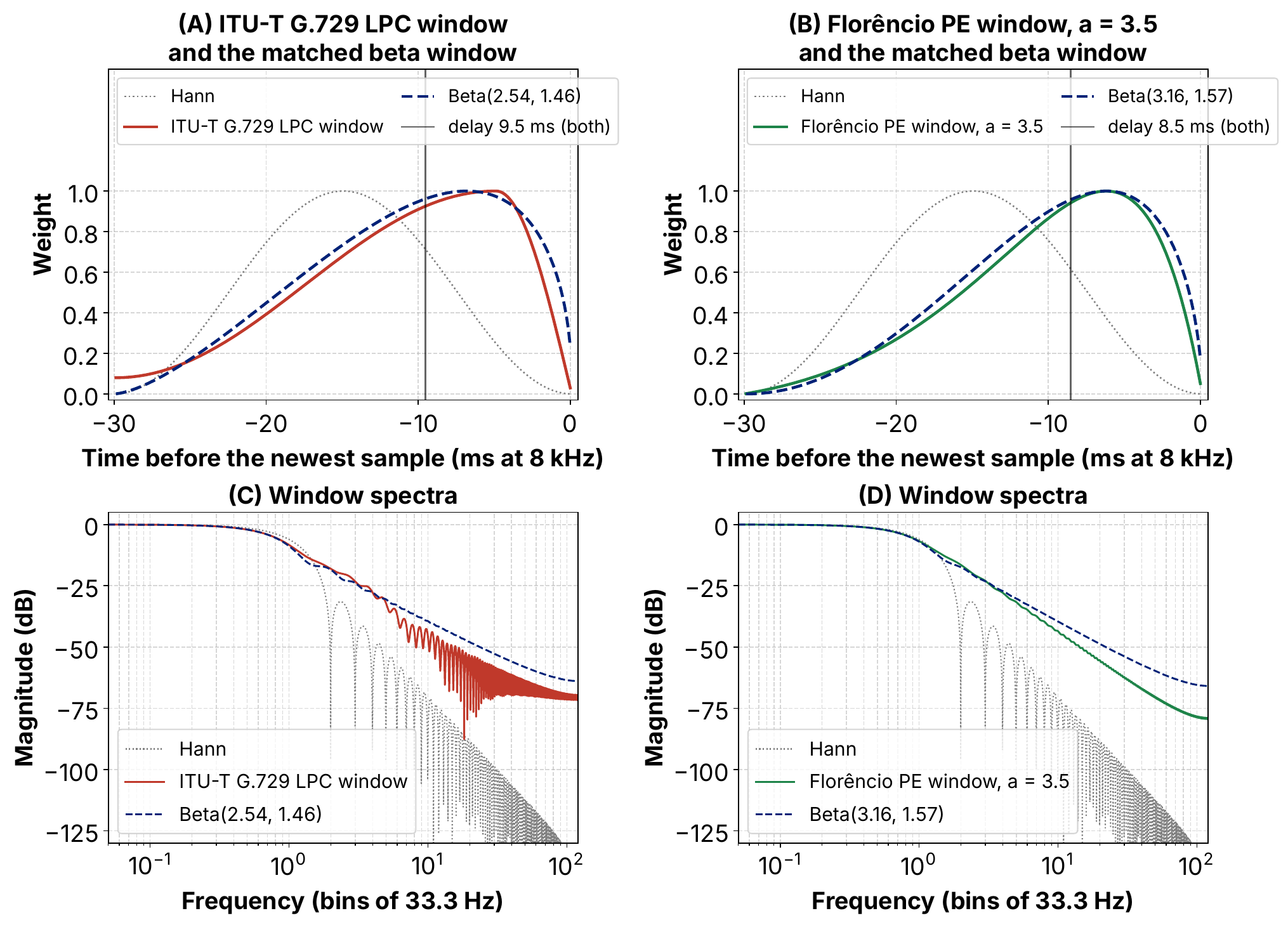}
\caption{{\bf Low-delay speech-analysis windows vs.\ beta windows (240 samples, 30~ms at 8~kHz; bins of 33.3~Hz).}  Windows are in time order, newest sample at the right; each equivalent filter's impulse response is the mirror image.  (A) The ITU-T G.729 LPC window and the beta window $\text{Beta}(2.54, 1.46)$ with the same 3~dB bandwidth (1.20 bins) and energy-weighted delay (9.5~ms); the dotted curve is a symmetric Hann window.  (B) Florêncio's parabolic-exponential window $\eta(1-\eta)e^{-3.5\eta}$ ($\eta$ = sample age) and $\text{Beta}(3.16, 1.57)$, matched in the same way (1.33 bins, 8.5~ms).  (C, D) Window spectra.}
\label{fig:low_delay_windows}
\end{figure}

\paragraph{Low-delay analysis windows.}  Asymmetric windows of finite support have a separate history in low-delay speech analysis, reviewed by \citet{rozman2020asymmetric}.  \citet{florencio1991use} started from the sweep-exponential $\eta e^{-a\eta}$ of recursive linear-predictive-coding (LPC) windowing, where $\eta \in (0, 1)$ is the age of a sample in the frame, and made it finite either by truncation or, to remove the step at the oldest end, by multiplying it by the linear ramp $1 - \eta$, which is half of a triangular window.  The result is his parabolic-exponential (PE) window $w(\eta) = \eta(1 - \eta) e^{-a\eta}$.  It can be read two ways: as the envelope of an order-2 gammatone, $\eta e^{-a\eta}$, tapered by a linear ramp, or as the envelope of an order-1 gammatone, a plain decaying exponential $e^{-a\eta}$, multiplied by a full Welch (parabolic) window $\eta(1 - \eta)$, which gives the window its name.  The ITU-T G.729 coder~\citep{itu1996g729} analyzes its 240-sample (30~ms) frames with half a Hamming window that peaks 39 samples (about 5~ms) before the newest sample, spliced onto a quarter cosine cycle that falls toward zero at the newest sample.  Fig.~\ref{fig:low_delay_windows} compares each with the beta window of the same length, 3~dB bandwidth, and energy-weighted delay $\sum \eta w^2 / \sum w^2$, which is Florêncio's delay measure.  These windows and their beta matches are written in time order, oldest sample first ($t = 1 - \eta$), so weight near the newest sample shows up as $\alpha > \beta$, the mirror image of an asymmetric betatone.  The general beta mechanism, two exponents on a finite span, gives windows roughly equivalent to these purpose-built constructions:
\begin{itemize}
    \item The distance-weighted leakage is within 0.7~dB: $-17.4$~dB for the beta window vs.\ $-17.8$~dB for G.729, and $-17.9$~dB for the beta window vs.\ $-18.6$~dB for Florêncio's window with $a = 3.5$ (the value he used in an LPC vocoder).
    \item The beta windows have no sidelobes above $-63$~dB, where G.729 has one at $-25$~dB and the PE window one at $-45$~dB.  Their noise bandwidths are lower too: harris's indicator is 8.8\% vs.\ 11.3\% for G.729, and 9.8\% vs.\ 11.9\% for the PE window.
    \item Far out, the beta windows are worse, 5 to 6~dB above G.729 and 4 to 12~dB above the PE window between 10 and 120~bins.  To concentrate weight near the newest sample at a fixed bandwidth, a beta window must lower its exponent at that end to $\beta \approx 1.5$, which already limits its continuous-time asymptotic decay to about $-9$~dB/octave, and with $1 < \beta < 2$ it falls to zero there with an infinite slope.  With 240 samples, that fall is sampled as nearly a step: the last sample is 0.23 of the peak for the G.729 match (0.18 for the PE match), and between 20 and 80 bins the spectrum falls at only 7 to 8~dB/octave.  G.729 falls at the same rate, because of its 0.08 Hamming pedestal at the oldest end, but from a lower level, because its step is smaller and sits at the lightly weighted end.  Florêncio's exponential tilt keeps a linear zero at both ends (last sample 0.05), and his window falls at 10 to 12~dB/octave.
\end{itemize}
In impulse-response orientation ($t$ from the onset), the tilted envelope $t^{\alpha - 1}(1 - t)^{\beta - 1} e^{-\lambda t}$ contains the beta envelope ($\lambda = 0$), Florêncio's PE window ($\alpha = \beta = 2$), and the truncated gamma envelope ($\beta = 1$).  It is a natural three-parameter extension of the betatone if faster decay at the early-peak end matters.

\paragraph{Windows, filters, and the direction of time.}  A short-time spectrum computed with window $w$ correlates the signal with the modulated window, which is the same as convolving it with the time-reversed window.  So the window's weight as a function of sample age \emph{is} the impulse response of the equivalent filterbank channel.  A low-delay window, with its mean right of center in time order (toward the newest sample), is therefore a filter with its mean left of center: an early peak and a short group delay, like a gammatone or an asymmetric betatone.  Read as an impulse response, Florêncio's PE window is an order-2 gammatone envelope tapered to finite support by a linear ramp over its whole length, the kind of taper one might use to make a gammatone finite.  The amplitude-weighted mean age $\sum \eta w / \sum w$ is the group delay of the channel at its center frequency: 11.2~ms for G.729 and 10.9~ms for its beta match, against 15~ms for a symmetric 30~ms window.  For a beta window in time order, the amplitude- and energy-weighted delays are $\beta/(\alpha + \beta)$ and $(2\beta - 1)/(2\alpha + 2\beta - 2)$ of the frame, the means of $\text{Beta}(\beta, \alpha)$ and $\text{Beta}(2\beta - 1, 2\alpha - 1)$ in sample age: 0.365 and 0.320 for $\text{Beta}(2.54, 1.46)$.  The same reversal matters when betatones are used as convolutional-layer kernels.  What deep-learning libraries call convolution is a correlation: the kernel is written as a weighting in time order, the reverse of the impulse response.  In an early time-convolutional neural network, \citet*{homma1988artificial} wrote their dynamic neuron as a correlation and noted the equivalence up to time reversal.  An asymmetric betatone $\text{Beta}(\alpha, \beta)$ with $\alpha < \beta$ therefore enters such a layer as the kernel $\text{Beta}(\beta, \alpha)$, which is a low-delay analysis window.

\section{Conclusions}\label{sec:conclusions}
\label{sec:conclusion}

Beta envelopes give auditory filters and analysis windows finite support without truncation or a secondary window.  One two-parameter family covers symmetric Gabor approximations ($\alpha = \beta$), asymmetric gammatone-like filters with an early peak and low latency ($\alpha < \beta$), and the rectangular and Welch windows.  Its spectra decay at $-6\min(\alpha, \beta)$~dB/octave, and its far-out leakage is comparable to that of the Kaiser--Bessel and sine-power windows.  In the symmetric case, those windows, discrete prolate spheroidal sequences, approximate confined Gaussians, and truncated Gaussians all have much lower near-in sidelobes at the same 3~dB bandwidth; the betatone's case rests instead on breadth and simplicity: one family for symmetric and gammatone-like filters, envelopes built from powers alone, a closed-form design, and vanishing ends, which give faster asymptotic decay and lower far-out leakage than truncated Gaussians or truncated gammatones.  Tying the peak location to the channel bandwidth lets wide channels approach the gammatone envelope while narrow channels relax toward symmetry.  Betatones can be designed for any 3~dB bandwidth above the rectangular-window limit, exactly by root finding or with a differentiable closed form, and real betatones can be designed to reject DC exactly.

No FIR filter of $L$ taps has a noise bandwidth below $f_s/L$, so a 25~ms kernel at 16~kHz cannot realize the lowest channels of an ERB-matched filterbank on the ERB scale.  Betatones make this limit explicit with a configurable floor, where truncated Gaussians with LEAF's closed-form $\sigma$ silently deliver wider bandwidths than requested (root-finding $\sigma$ meets the feasible requests, but no $\sigma$ meets the rest); with 512-tap kernels (32~ms at 16~kHz), a betatone bank realizes the ERB scale exactly for center frequencies from 77~Hz up, where $\text{ERB}(f)$ reaches the noise bandwidth of the 1-bin floor.  Because the center frequencies and bandwidths of learnable frontends tend to stay near their initial values~\citep{schluter2022efficientleaf,anderson2023learnable}, betatones offer an initialization that delivers the intended auditory scale.  To our knowledge, it has not been shown either way whether more realistic, auditory-like filters make machine-hearing systems such as speech recognizers work better.  Betatones provide a uniform mechanism for comparison of such filter shapes in systems such as LEAF, and are a bet on the more auditory approach, without proof that it matters there.  We leave downstream classification experiments with betatone frontends to future work, including that question and whether lower far-out leakage outweighs the betatone's higher near-in sidelobes in the context of end-to-end training.

\section*{Acknowledgments}
We thank Ashok Popat for his comments on a draft.

The author did the initial analysis and illustrations in Matlab.  The work was then moved to Python and developed further with substantial help from Claude, an AI model made by Anthropic, working under the author's direction.  Claude wrote and ran the ancillary notebook: the window and filter definitions, the numerical analysis behind every quoted number, and the plotting code for every figure.  It also checked derivations and closed forms numerically, helped find and read prior work, triaged the Deep Review reports described below, and drafted and revised text in response to the author's many requests.  The author chose the problem and the approach, made the technical and editorial decisions, checked the results, and takes full responsibility for the content.

We also acknowledge Gemini in Google Research's Deep Review, whose reports on successive drafts found related work that we then compared against or cited, including EfficientLEAF, the study of filterbank initialization by Anderson, Kinnunen, and Harte, discrete prolate spheroidal sequences, and approximate confined Gaussian windows; suggested the secondary-window baselines; helped assess the relevance of Rozman and Kodek's asymmetric windows; and caught errors, among them an incorrect reference and an uncompensated $1/\tau$ decay in the Bessel carrier of the beta-windowed APGF family.

\bibliographystyle{plainnat}
\bibliography{betatone}

@book{proakis2007digital,
  author    = {Proakis, John G. and Manolakis, Dimitris G.},
  title     = {Digital Signal Processing: Principles, Algorithms, and Applications},
  edition   = {4th},
  publisher = {Pearson Prentice Hall},
  address   = {Upper Saddle River, NJ},
  year      = {2007}
}

@article{harris1978use,
  title={On the use of windows for harmonic analysis with the discrete {Fourier} transform},
  author={harris, fred},
  journal={Proceedings of the IEEE},
  volume={66},
  number={1},
  pages={51--83},
  year={1978}
}

@inproceedings{zeghidour2021leaf,
  title={{LEAF}: A learnable frontend for audio classification},
  author={Zeghidour, Neil and Teboul, Olivier and de Chaumont Quitry, F{\'e}lix and Tagliasacchi, Marco},
  booktitle={International Conference on Learning Representations (ICLR)},
  year={2021}
}

@book{lyon2017human,
  title={Human and Machine Hearing: Extracting Meaning from Sound},
  author={Lyon, Richard F.},
  year={2017},
  publisher={Cambridge University Press}
}

@article{gabor1946theory,
  title={Theory of communication. {Part 1}: The analysis of information},
  author={Gabor, Dennis},
  journal={Journal of the Institution of Electrical Engineers -- Part III: Radio and Communication Engineering},
  volume={93},
  number={26},
  pages={429--441},
  year={1946}
}

@incollection{patterson1992complex,
  title={Complex sounds and auditory images},
  author={Patterson, R. D. and Robinson, K. and Holdsworth, J. and McKeown, D. and Zhang, C. and Allerhand, M.},
  booktitle={Auditory Physiology and Perception},
  editor={Cazals, Yves and Demany, Laurent and Horner, Kim},
  pages={429--446},
  publisher={Pergamon Press},
  address={Oxford},
  year={1992}
}

@article{irino1997gammachirp,
  title={A time-domain, level-dependent auditory filter: The gammachirp},
  author={Irino, Toshio and Patterson, Roy D.},
  journal={The Journal of the Acoustical Society of America},
  volume={101},
  number={1},
  pages={412--419},
  year={1997}
}

@article{glasberg1990derivation,
  title={Derivation of auditory filter shapes from notched-noise data},
  author={Glasberg, Brian R. and Moore, Brian C. J.},
  journal={Hearing Research},
  volume={47},
  number={1--2},
  pages={103--138},
  year={1990}
}

@inproceedings{ravanelli2018speaker,
  title={Speaker recognition from raw waveform with {SincNet}},
  author={Ravanelli, Mirco and Bengio, Yoshua},
  booktitle={IEEE Spoken Language Technology Workshop (SLT)},
  pages={1021--1028},
  year={2018}
}

@article{luo2019conv,
  title={{Conv-TasNet}: Surpassing ideal time--frequency magnitude masking for speech separation},
  author={Luo, Yi and Mesgarani, Nima},
  journal={IEEE/ACM Transactions on Audio, Speech, and Language Processing},
  volume={27},
  number={8},
  pages={1256--1266},
  year={2019}
}

@inproceedings{schluter2022efficientleaf,
  title={{EfficientLEAF}: A faster learnable audio frontend of questionable use},
  author={Schl{\"u}ter, Jan and Gutenbrunner, Gerald},
  booktitle={30th European Signal Processing Conference (EUSIPCO)},
  year={2022},
  note={arXiv:2207.05508}
}

@inproceedings{anderson2023learnable,
  title={Learnable frontends that do not learn: Quantifying sensitivity to filterbank initialisation},
  author={Anderson, Mark and Kinnunen, Tomi and Harte, Naomi},
  booktitle={IEEE International Conference on Acoustics, Speech and Signal Processing (ICASSP)},
  year={2023},
  note={arXiv:2302.10014}
}

@article{welch1967use,
  title={The use of fast {Fourier} transform for the estimation of power spectra: A method based on time averaging over short, modified periodograms},
  author={Welch, Peter D.},
  journal={IEEE Transactions on Audio and Electroacoustics},
  volume={15},
  number={2},
  pages={70--73},
  year={1967}
}

@article{chen1999beta,
  title={Beta kernel estimators for density functions},
  author={Chen, Song Xi},
  journal={Computational Statistics \& Data Analysis},
  volume={31},
  number={2},
  pages={131--145},
  year={1999}
}

@article{chen2000beta,
  title={Beta kernel smoothers for regression curves},
  author={Chen, Song Xi},
  journal={Statistica Sinica},
  volume={10},
  number={1},
  pages={73--91},
  year={2000}
}

@article{hansen2005exact,
  title={Exact mean integrated squared error of higher order kernel estimators},
  author={Hansen, Bruce E.},
  journal={Econometric Theory},
  volume={21},
  pages={1031--1057},
  year={2005}
}

@book{silver1949microwave,
  title={Microwave Antenna Theory and Design},
  editor={Silver, Samuel},
  series={MIT Radiation Laboratory Series},
  volume={12},
  publisher={McGraw-Hill},
  address={New York},
  edition={First},
  year={1949},
  note={Sec.~6.6, Table~6.1, pp.~186--187; Sec.~6.8, pp.~193--194}
}

@article{nuttall1981some,
  title={Some windows with very good sidelobe behavior},
  author={Nuttall, Albert H.},
  journal={IEEE Transactions on Acoustics, Speech, and Signal Processing},
  volume={29},
  number={1},
  pages={84--91},
  year={1981}
}

@misc{ansari2022spectnet,
  title={{SpectNet}: End-to-end audio signal classification using learnable spectrogram features},
  author={Ansari, Md. Istiaq and Hasan, Taufiq},
  year={2022},
  note={arXiv:2211.09352}
}

@inproceedings{florencio1991use,
  title={On the use of asymmetric windows for reducing the time delay in real-time spectral analysis},
  author={Flor{\^e}ncio, Dinei A. F.},
  booktitle={IEEE International Conference on Acoustics, Speech, and Signal Processing (ICASSP)},
  pages={3261--3264},
  address={Toronto},
  year={1991},
  doi={10.1109/ICASSP.1991.150149}
}

@misc{itu1996g729,
  title={Recommendation {G.729}: Coding of speech at 8 kbit/s using conjugate-structure algebraic-code-excited linear prediction ({CS-ACELP})},
  author={{ITU-T}},
  howpublished={International Telecommunication Union, Geneva},
  year={1996}
}

@incollection{rozman2020asymmetric,
  title={Asymmetric windows in digital signal processing},
  author={Rozman, Robert},
  booktitle={Advances in Computers},
  volume={116},
  pages={183--249},
  publisher={Elsevier},
  year={2020},
  doi={10.1016/bs.adcom.2019.07.004}
}

@inproceedings{homma1988artificial,
  title={An artificial neural network for spatio-temporal bipolar patterns: Application to phoneme classification},
  author={Homma, Toshiteru and Atlas, Les E. and Marks, II, Robert J.},
  booktitle={Neural Information Processing Systems (NIPS 1987)},
  editor={Anderson, Dana Z.},
  pages={31--40},
  publisher={American Institute of Physics},
  address={New York},
  year={1988}
}

@article{pearson1895contributions,
  title={Contributions to the mathematical theory of evolution. {II}. {Skew} variation in homogeneous material},
  author={Pearson, Karl},
  journal={Philosophical Transactions of the Royal Society of London (A)},
  volume={186},
  pages={343--414},
  year={1895}
}

@article{rozman2007using,
  title={Using asymmetric windows in automatic speech recognition},
  author={Rozman, Robert and Kodek, Du{\v{s}}an M.},
  journal={Speech Communication},
  volume={49},
  number={4},
  pages={268--276},
  year={2007},
  doi={10.1016/j.specom.2007.01.012}
}

@article{slepian1978prolate,
  title={Prolate spheroidal wave functions, {Fourier} analysis, and uncertainty---{V}: The discrete case},
  author={Slepian, David},
  journal={Bell System Technical Journal},
  volume={57},
  number={5},
  pages={1371--1430},
  year={1978},
  doi={10.1002/j.1538-7305.1978.tb02104.x}
}

@article{starosielec2014discrete,
  title={Discrete-time windows with minimal {RMS} bandwidth for given {RMS} temporal width},
  author={Starosielec, Sebastian and H{\"a}gele, Daniel},
  journal={Signal Processing},
  volume={102},
  pages={240--246},
  year={2014},
  doi={10.1016/j.sigpro.2014.03.033}
}

@book{oppenheim2010discrete,
  title={Discrete-Time Signal Processing},
  author={Oppenheim, Alan V. and Schafer, Ronald W.},
  edition={3rd},
  publisher={Pearson},
  address={Upper Saddle River, NJ},
  year={2010}
}

@article{bochner1935summation,
  title={Summation of multiple {Fourier} series by spherical means},
  author={Bochner, Salomon},
  journal={Proceedings of the National Academy of Sciences of the United States of America},
  volume={21},
  number={6},
  pages={353--355},
  year={1935},
  doi={10.1073/pnas.21.6.353}
}

@book{stein1993harmonic,
  title={Harmonic Analysis: Real-Variable Methods, Orthogonality, and Oscillatory Integrals},
  author={Stein, Elias M.},
  series={Princeton Mathematical Series},
  volume={43},
  publisher={Princeton University Press},
  address={Princeton, NJ},
  year={1993}
}

@techreport{lyon1993phong,
  title={Phong Shading Reformulation for Hardware Renderer Simplification},
  author={Lyon, Richard F.},
  institution={Apple Computer, Inc., Advanced Technology Group},
  type={Apple Technical Report},
  number={43},
  month={August},
  year={1993}
}

@article{parzen1957consistent,
  title={On consistent estimates of the spectrum of a stationary time series},
  author={Parzen, Emanuel},
  journal={Annals of Mathematical Statistics},
  volume={28},
  pages={329--348},
  year={1957}
}

@article{parzen1961mathematical,
  title={Mathematical considerations in the estimation of spectra},
  author={Parzen, Emanuel},
  journal={Technometrics},
  volume={3},
  number={2},
  pages={167--190},
  year={1961}
}

@article{bochner1936summation,
  title={Summation of multiple {Fourier} series by spherical means},
  author={Bochner, Salomon},
  journal={Transactions of the American Mathematical Society},
  volume={40},
  number={2},
  pages={175--207},
  year={1936},
  doi={10.1090/S0002-9947-1936-1501870-1}
}

@article{stein1958localization,
  title={Localization and summability of multiple {Fourier} series},
  author={Stein, Elias M.},
  journal={Acta Mathematica},
  volume={100},
  pages={93--147},
  year={1958},
  doi={10.1007/BF02559603}
}

@book{papoulis1962fourier,
  author    = {Papoulis, Athanasios},
  title     = {The {F}ourier Integral and Its Applications},
  publisher = {McGraw-Hill},
  address   = {New York},
  year      = {1962}
}

@book{silverman1986density,
  title={Density Estimation for Statistics and Data Analysis},
  author={Silverman, Bernard W.},
  series={Monographs on Statistics and Applied Probability},
  volume={26},
  publisher={Chapman and Hall},
  address={London},
  year={1986}
}

@book{hardle1991smoothing,
  title={Smoothing Techniques: With Implementation in {S}},
  author={H{\"a}rdle, Wolfgang},
  series={Springer Series in Statistics},
  publisher={Springer},
  address={New York},
  year={1991}
}

@article{patterson1976auditory,
  title={Auditory filter shapes derived with noise stimuli},
  author={Patterson, Roy D.},
  journal={The Journal of the Acoustical Society of America},
  volume={59},
  number={3},
  pages={640--654},
  year={1976}
}

@article{aertsen1980spectro,
  title={Spectro-temporal receptive fields of auditory neurons in the grassfrog. {I}. {C}haracterization of tonal and natural stimuli},
  author={Aertsen, A. M. H. J. and Johannesma, P. I. M.},
  journal={Biological Cybernetics},
  volume={38},
  number={4},
  pages={223--234},
  year={1980},
  doi={10.1007/BF00337015}
}

@article{hohmann2002frequency,
  title={Frequency analysis and synthesis using a {G}ammatone filterbank},
  author={Hohmann, Volker},
  journal={Acta Acustica united with Acustica},
  volume={88},
  number={3},
  pages={433--442},
  year={2002}
}

@article{norton1976new,
  author  = {Norton, Robert H. and Beer, Reinhard},
  title   = {New apodizing functions for {Fourier} spectrometry},
  journal = {Journal of the Optical Society of America},
  volume  = {66},
  number  = {3},
  pages   = {259--264},
  year    = {1976},
  doi     = {10.1364/JOSA.66.000259}
}

@article{anterrieu2002apodization,
  author  = {Anterrieu, Eric and Waldteufel, Philippe and Lannes, Andr{\'e}},
  title   = {Apodization functions for {2-D} hexagonally sampled synthetic aperture imaging radiometers},
  journal = {IEEE Transactions on Geoscience and Remote Sensing},
  volume  = {40},
  number  = {12},
  pages   = {2531--2542},
  year    = {2002}
}

@techreport{doerry2017catalog,
  author      = {Doerry, Armin W.},
  title       = {Catalog of Window Taper Functions for Sidelobe Control},
  institution = {Sandia National Laboratories},
  number      = {SAND2017-4042},
  year        = {2017}
}

@incollection{lyon1997allpole,
  author    = {Lyon, Richard F.},
  title     = {All-pole models of auditory filtering},
  booktitle = {Diversity in Auditory Mechanics},
  editor    = {Lewis, E. R. and others},
  publisher = {World Scientific},
  address   = {Singapore},
  year      = {1997},
  pages     = {205--211}
}

@article{katsiamis2007practical,
  author  = {Katsiamis, Andreas G. and Drakakis, Emmanuel M. and Lyon, Richard F.},
  title   = {Practical gammatone-like filters for auditory processing},
  journal = {EURASIP Journal on Audio, Speech, and Music Processing},
  volume  = {2007},
  pages   = {063685},
  year    = {2007},
  doi     = {10.1155/2007/63685}
}

\end{document}